\documentclass[11pt,a4paper]{article}

\usepackage[T1]{fontenc}
\usepackage{iftex}
\ifPDFTeX
\fi
\usepackage{lmodern}
\usepackage{amsmath,amssymb,amsthm,mathtools}
\usepackage{bm}
\usepackage{mathrsfs}
\usepackage{graphicx,subcaption}
\usepackage{booktabs}
\usepackage{array}
\usepackage{multirow}
\usepackage{tabularx}
\usepackage[section]{placeins}
\usepackage[font=small,labelfont=bf]{caption}
\usepackage{algorithm}
\usepackage{algpseudocode}
\usepackage{hyperref}
\usepackage{cleveref}
\usepackage{geometry}
\usepackage{microtype}
\usepackage{xcolor}
\usepackage{enumitem}
\usepackage{authblk}
\usepackage{longtable}
\numberwithin{equation}{section}
\usepackage{tikz}
\usetikzlibrary{quantikz2}
\hypersetup{
  colorlinks=true,
  linkcolor=blue!60!black,
  citecolor=green!50!black,
  urlcolor=blue!60!black
}

\theoremstyle{plain}
\newtheorem{theorem}{Theorem}[section]

\newtheorem{proposition}[theorem]{Proposition}

\theoremstyle{definition}

\newcommand{\ii}{\mathrm{i}}
\newcommand{\dd}{\mathrm{d}}
\newcommand{\e}{\mathrm{e}}
\newcommand{\R}{\mathbb{R}}
\newcommand{\C}{\mathbb{C}}
\renewcommand{\ket}[1]{\lvert #1\rangle}
\renewcommand{\bra}[1]{\langle #1\rvert}

\newcommand{\ba}{\overline a}
\newcommand{\bb}{\overline b}
\newcommand{\bk}{\overline k}
\newcommand{\bR}{\overline R}
\newcommand{\bC}{\overline C}

\newcommand{\bphi}{\overline\phi}
\newcommand{\bpsi}{\overline\psi}
\newcolumntype{Y}{>{\raggedright\arraybackslash}X}

\allowdisplaybreaks
\begin{document}

\title{\bfseries Hybrid quantum inverse scattering for soliton
and radiation dynamics in reduced  AKNS systems}

\author[1,2]{Hongjuan Tian}
\affil[1]{School of Computer and Information Engineering (School of Artificial Intelligence), Henan Normal University,
                Xinxiang, 453007, China}
\affil[2]{Key Laboratory of Artificial Intelligence and Personalized Learning in Education of Henan Province,
                Xinxiang, 453007, China}

\author[1]{Jiaxi Peng}
\author[3,*]{Hu Jin}
\affil[3]{School of Electrical Engineering, Hanyang University,
                Ansan, 15590, Republic of Korea}
\affil[*]{Corresponding author: \texttt{hjin@hanyang.ac.kr}}
\date{}

\maketitle


\begin{abstract}
We develop a hybrid quantum inverse scattering transform
(HQ-IST) for isospectral Ablowitz--Kaup--Newell--Segur
(AKNS) flows under the compact reduction $r=-q^*$
with rapidly decaying initial data.
The framework exploits the common spatial spectral problem
and Gelfand--Levitan--Marchenko (GLM) formulation while
incorporating the distinct temporal evolutions of compatible
flows through their respective spectral dispersions.
We establish the conditions for unitary spatial propagation
and construct a midpoint Strang direct-scattering circuit
that achieves second-order accuracy on a fixed spatial
interval.
For $N_s$ spatial slices and an $m$-qubit spectral register, it matches
Lie--Trotter's $O(N_s m)$ high-level rotation scaling without additional
propagation ancillas.
We further develop a common construction of temporal phase
circuits for polynomial spectral dispersions of fixed degree
$d_\Omega$, requiring $O(m^{d_\Omega})$ high-level phase gates.
The discrete scattering data are computed and evolved
classically, and quantum singular value transformation
(QSVT) is used to solve the discretized GLM equations
after classical assembly and any required preconditioning.
Ideal statevector simulations consider the focusing
nonlinear Schr\"odinger (NLS) and real modified
Korteweg--de Vries (mKdV) equations as representative flows.
For an NLS single-soliton benchmark at $N_s=1024$,
midpoint Strang reduces the maximum spurious reflection
by a factor of approximately $120$ relative to Lie--Trotter.
Four reflectionless benchmarks yield a maximum final-time
relative $L^2$ error of $6.21\times10^{-5}$ against exact
soliton solutions.
Three real mKdV benchmarks with nonzero reflection resolve
left-going radiation, either alone or alongside right-moving
solitons.
The largest final-time relative $L^2$ discrepancies against
independent numerical PDE solutions are $2.33\times10^{-4}$
over the full real-field profiles and $2.37\times10^{-4}$
over the radiation windows.
\end{abstract}


\section{Introduction}\label{sec:introduction}

Integrable nonlinear evolution equations describe coherent wave
propagation and interactions governed by the interplay between
nonlinearity and dispersion. The inverse scattering transform (IST)
provides a spectral framework for analysing these dynamics.
The Ablowitz--Kaup--Newell--Segur (AKNS) formulation organizes a
hierarchy of compatible nonlinear flows that share a common spatial
spectral problem but differ in their temporal
operators~\cite{Lax1968,ZakharovShabat1972,AKNS1974}.
Appropriate reductions of the AKNS potentials yield physically
relevant equations, including the focusing nonlinear Schr\"odinger
(NLS) and modified Korteweg--de Vries (mKdV) equations.
These reductions can be characterized by symmetry constraints on
the associated linear spectral
problem~\cite{Mikhailov1981Reduction}.
In particular, for the AKNS potentials $q$ and $r$, the compact
reduction $r=-q^*$ makes the spatial generator anti-Hermitian
for real spectral parameters, resulting in unitary spatial
propagation.
The additional restriction $q=q^*$ reduces the compatible
third-order flow to the real mKdV equation.
The common spatial spectral problem and its unitary structure
provide a basis for developing a quantum scattering framework
that is applicable to different compatible AKNS flows.

For rapidly decaying fields on the full line, IST maps a prescribed
initial field to continuous scattering data associated with
radiation and discrete scattering data associated with solitons.
These data evolve explicitly in the spectral domain, and the
physical field is reconstructed through the
Gelfand--Levitan--Marchenko (GLM)
equations~\cite{AKNS1974,AblowitzSegur1981}.
This separation allows the physical field to be reconstructed at
selected times without advancing through intermediate physical-time
steps.
While exact solution families for integrable equations and their
extensions can be constructed using bilinear and Darboux methods,
direct linearization, and Cauchy matrix
approaches~\cite{Hirota1972mKdV,Hirota2004,MatveevSalle1991,Santini1984,Tian2026ExtendedAKNS},
numerical IST provides a systematic approach to solving
initial-value problems from prescribed initial data.
Its accuracy depends on both the computation of the scattering
data and the numerical solution of the inverse scattering problem.
Classical numerical methods include transfer-matrix schemes and
fast nonlinear Fourier transforms for direct
scattering~\cite{BoffettaOsborne1992,WahlsPoor2015,Chimmalgi2019FastNFT,Vasylchenkova2019SolitonicSpectra},
and Marchenko, block Toeplitz, and Riemann--Hilbert methods for
inverse
reconstruction~\cite{Arico2011,Medvedev2024GLM,TrogdonOlver2013,ZhangChen2025CSF}.

The application of quantum computing to nonlinear partial
differential equations (PDEs) is challenging because quantum
circuits implement linear unitary operations, whereas the
physical fields evolve nonlinearly.
Existing approaches include Carleman linearization for dissipative
nonlinear differential equations~\cite{Liu2021Nonlinear} and
differentiable or variational quantum circuits for nonlinear
problems~\cite{Kyriienko2021DQC,Lubasch2020Nonlinear}.
Schr\"odingerization addresses the related problem of representing
linear nonunitary dynamics in an enlarged Hamiltonian
system~\cite{JinLiuYu2024Schrodingerization}.
For integrable equations, IST offers a different approach
by mapping the nonlinear evolution of the physical field
to explicit linear evolution of the scattering data.
Under the compact AKNS reduction, direct scattering involves
unitary spatial propagation on the real spectral axis, the
continuous scattering data evolve through explicit phase factors,
and the discretized GLM equations form linear systems.
These properties allow quantum algorithms for Hamiltonian
simulation and linear systems, including quantum singular value
transformation (QSVT), to be incorporated into the IST
framework~\cite{Lloyd1996,HHL2009,Gilyen2019}.

Recent studies have applied quantum and hybrid algorithms to
integrable wave equations.
K\"ocher et al.\ combined classical Fourier operations with
variational quantum updates for the NLS equation in a
physical-time-stepping scheme~\cite{Kocher2025HybridNLS}.
Staino, Gaitan, and Basu investigated single- and multiple-soliton
dynamics of the KdV equation using a classical--quantum PDE
solver~\cite{Staino2025KdV}.
More closely related to the present work, Zhu et al.\ developed
a quantum algorithm for the focusing NLS equation based on
Lax-pair scattering, combining quantum direct scattering,
explicit spectral evolution, and QSVT-based inverse
reconstruction~\cite{QLAX2026}.
Their formulation is specific to the NLS equation, and they
identified equation-dependent circuit construction and operator
encoding as challenges in extending their approach to other
integrable equations.
For compatible AKNS flows, however, the shared spatial
spectral problem and reduction allow a common direct-scattering
circuit and inverse scattering formulation to be used,
while the temporal evolution is determined by the spectral
dispersion of each flow.
This observation motivates the development of a hybrid
quantum IST framework for compatible AKNS flows.

In this work, we develop a hybrid quantum inverse scattering
transform (HQ-IST) for isospectral AKNS flows under the compact
reduction, using the focusing NLS and real mKdV equations as
representative models.
The central idea is to exploit the common spatial spectral
problem and GLM formulation while incorporating the differences
between compatible flows through their respective spectral
dispersions.
We establish the conditions for unitary spatial propagation
and construct a midpoint Strang direct-scattering circuit
that achieves second-order accuracy in the spatial propagator.
For $N_s$ spatial slices and an $m$-qubit spectral register,
this circuit maintains the same asymptotic high-level rotation
count of $O(N_s m)$ as the Lie--Trotter circuit without
introducing additional propagation ancillas.
We also develop a common construction of temporal phase
circuits for polynomial spectral dispersions, requiring
$O(m^{d_\Omega})$ high-level phase gates for a fixed
polynomial degree $d_\Omega$.
The quadratic NLS and cubic mKdV phase circuits follow
as representative cases, requiring $O(m^2)$ and
$O(m^3)$ high-level phase gates, respectively.
For inverse reconstruction, we employ QSVT to solve the
discretized GLM equations incorporating both continuous
and discrete scattering data.
The computation and evolution of the discrete scattering
data, as well as GLM assembly and any required preconditioning,
are performed classically.
The physical field is recovered by rescaling the success-branch amplitudes extracted from the ideal statevector and mapping the result back to the physical collocation variables.

We assess the proposed HQ-IST through ideal statevector
simulations designed to examine both direct-scattering accuracy
and the reconstruction of soliton and radiation dynamics.
The midpoint Strang and Lie--Trotter circuits are compared
using identical midpoint potential samples to isolate the effect
of operator splitting on the scattering accuracy.
Four reflectionless single- and two-soliton benchmarks for the
focusing NLS and real mKdV equations are used to evaluate the
reconstruction accuracy against exact solutions.
Since the continuous-spectrum phase evolution has no effect
on exact reflectionless data, we further consider three real
mKdV benchmarks with nonzero reflection, including pure
radiation and the coexistence of solitons and radiation.
These benchmarks allow the cubic phase evolution to be assessed
through its contribution to the reconstructed radiation field.
The reconstructed fields are compared with independent numerical
PDE solutions over both the full profiles and selected radiation
windows.
For the nonzero-reflection benchmarks, we additionally compare
the QSVT-based and classical LU-based reconstructions obtained
from identical discretized GLM systems to assess the agreement
between the two inverse solvers.

The remainder of this paper is organized as follows.
Section~\ref{sec:formulation} presents the AKNS scattering
formulation and the conditions for unitary spatial propagation.
Section~\ref{sec:direct} develops the quantum circuits for direct
scattering and spectral time evolution.
Section~\ref{sec:inverse} describes the inverse reconstruction
and the overall hybrid computational framework.
Section~\ref{sec:verification} presents the numerical results,
and Section~\ref{sec:conclusion} concludes the paper.

\section{AKNS scattering formulation and unitary spatial propagation}
\label{sec:formulation}

This section establishes the mathematical basis for HQ-IST.
We first identify the conditions under which the common AKNS
spatial spectral problem admits unitary propagation and
describe how the temporal operators of compatible flows
determine their spectral dispersions.
We then define the continuous and discrete scattering data
used in direct scattering and GLM reconstruction.

\subsection{Unitary spatial propagation and compatible AKNS flows}
\label{sec:unitary-flows}

At each fixed time $t$, we consider sufficiently smooth,
complex-valued potentials $q(x,t)$ and $r(x,t)$ that decay
rapidly as $x\to\pm\infty$.
The AKNS spatial spectral problem is
\begin{equation}
 \Phi_x=U(x,t;k)\Phi,\qquad
 U=-\ii k\sigma_3+Q,\qquad
 Q=
 \begin{pmatrix}
 0&q\\
 r&0
 \end{pmatrix},
 \label{eq:akns}
\end{equation}
where $\Phi\in\C^2$ is the auxiliary eigenfunction,
$k\in\C$ is the spectral parameter, and
$\sigma_1,\sigma_2,\sigma_3$ are the Pauli matrices.
The symbols $*$ and $\dagger$ denote complex conjugation
and the Hermitian adjoint, respectively.

The following proposition establishes the conditions under
which the auxiliary spatial propagation is unitary in the
standard Euclidean inner product.

\begin{proposition}[Unitary spatial propagation]
\label{prop:unitary}
Let $I_x\subseteq\R$ be a spatial interval of nonzero length.
At fixed $t$ and $k$, the propagator of Eq.~\eqref{eq:akns}
between any two points of $I_x$ is unitary if and only if
\begin{equation}
 k\in\R,\qquad r(x,t)=-q(x,t)^*
 \quad\text{for all }x\in I_x.
 \label{eq:reduction}
\end{equation}
Under these conditions, the propagator belongs to $SU(2)$.
\end{proposition}

\begin{proof}
The derivative of the squared norm is
\begin{equation}
 \frac{\dd}{\dd x}(\Phi^\dagger\Phi)
 =\Phi^\dagger(U+U^\dagger)\Phi,\qquad
 U+U^\dagger=
 \begin{pmatrix}
 2\operatorname{Im}k&q+r^*\\
 r+q^*&-2\operatorname{Im}k
 \end{pmatrix}.
 \label{eq:norm-derivative}
\end{equation}
Since the propagator is invertible, $\Phi(x)$ ranges over
$\C^2$ at each $x\in I_x$ as the initial vector varies.
Thus Eq.~\eqref{eq:norm-derivative} gives norm preservation
for every initial vector if and only if
$U+U^\dagger=0$ throughout $I_x$, which yields
Eq.~\eqref{eq:reduction}.
Since $\operatorname{tr}U=0$, Liouville's formula gives
unit determinant for the propagator.
The unitary propagator therefore belongs to $SU(2)$.
\end{proof}

We adopt the compact reduction $r=-q^*$ throughout.
Proposition~\ref{prop:unitary} implies that, for each real
spectral parameter, the spatial evolution of a normalized
two-component auxiliary state can be represented directly
by unitary operations on a single qubit.
This property is determined by the spatial spectral
problem, independently of the temporal operator associated
with a particular AKNS flow.

We now consider isospectral temporal evolutions, $k_t=0$,
governed by
\[
 \Phi_t=V(x,t;k)\Phi.
\]
Compatibility with Eq.~\eqref{eq:akns} requires the
zero-curvature condition
\begin{equation}
 U_t-V_x+[U,V]=0.
 \label{eq:zero-curvature}
\end{equation}
The temporal Lax matrices $V_2$ and $V_3$ for the second-
and third-order flows are given in Appendix~\ref{app:flows}.
Substituting these matrices into Eq.~\eqref{eq:zero-curvature}
under the compact reduction yields
\begin{align}
 \ii q_t-q_{xx}-2|q|^2q&=0,
 \label{eq:nls}\\
 q_t+q_{xxx}+6|q|^2q_x&=0.
 \label{eq:cmkdv}
\end{align}
Equations~\eqref{eq:nls} and \eqref{eq:cmkdv} are the
focusing NLS and complex mKdV equations, respectively,
corresponding to the second- and third-order flows of the
focusing NLS hierarchy.
The complex mKdV flow preserves the additional restriction
$q=q^*$ and hence reduces to the real mKdV equation,
\begin{equation}
 q_t+q_{xxx}+6q^2q_x=0,\qquad q\in\R,\quad r=-q.
 \label{eq:mkdv}
\end{equation}
More generally, a real linear combination of the temporal
Lax matrices, $V=\alpha V_2+\beta V_3$, generates the
mixed flow
\begin{equation}
 q_t+\ii\alpha(q_{xx}+2|q|^2q)
 +\beta(q_{xxx}+6|q|^2q_x)=0,
 \qquad \alpha,\beta\in\R.
 \label{eq:mixed}
\end{equation}

For rapidly decaying potentials, the asymptotic form of
the temporal Lax matrix as $x\to\pm\infty$ is
\[
 V_\infty=\ii\Omega(k)\sigma_3,
\]
where $\Omega(k)$ denotes the spectral dispersion of
the corresponding flow.
The temporal Lax matrices and their asymptotic limits are
derived in Appendix~\ref{app:flows}.
Table~\ref{tab:flows} summarizes the compatible flows
considered above and their spectral dispersions.

\begin{table}[!htbp]
\centering
\small
\caption{Compatible isospectral AKNS flows under the compact
reduction $r=-q^*$.}
\label{tab:flows}
\begin{tabular}{@{}lll@{}}
\toprule
Flow & Field equation & $\Omega(k)$\\
\midrule
Focusing NLS
 & Eq.~\eqref{eq:nls}
 & $2k^2$\\
Complex mKdV
 & Eq.~\eqref{eq:cmkdv}
 & $-4k^3$\\
Real mKdV
 & Eq.~\eqref{eq:mkdv}
 & $-4k^3$\\
Second/third mixed flow
 & Eq.~\eqref{eq:mixed}
 & $2\alpha k^2-4\beta k^3$\\
\bottomrule
\end{tabular}
\end{table}

Although these flows govern different nonlinear evolution
equations, they share the spatial spectral problem in
Eq.~\eqref{eq:akns} under the compact reduction.
For numerical direct scattering, classical samples of the
initial potential $q_0(x)=q(x,0)$ on a truncated interval
$[-L,L]$ determine the parameters of the spatial quantum
circuit.
For a fixed initial potential admissible for the flows
being considered and fixed spatial and spectral grids,
the same direct-scattering circuit can therefore be used
across these flows.
The inverse scattering formulation is also common to these
flows, while their different temporal evolutions enter
through $\Omega(k)$.
Since all spectral dispersions in Table~\ref{tab:flows}
are real for real $k$, the reflection coefficient evolves
through a unit-modulus phase factor that can be implemented
by controlled quantum phase gates.
The corresponding scattering-data evolution laws and
their quantum implementation are presented in
Sec.~\ref{sec:time}.

Among the flows listed in Table~\ref{tab:flows}, our numerical
validation considers focusing NLS and real mKdV.
Reflectionless benchmarks for both flows are presented in
Sec.~\ref{sec:reflectionless-reconstruction}, and real mKdV
benchmarks with nonzero reflection are presented in
Sec.~\ref{sec:mkdv-radiation}.

\subsection{Jost normalization and scattering data}
\label{sec:scattering}

The direct scattering transform determines the scattering
data by relating solutions of the spatial spectral problem
with prescribed asymptotic behaviour at spatial infinity.
These solutions, known as Jost solutions, provide the basis
for defining both the continuous and discrete scattering data.
At a fixed time $t$, we suppress the time argument and adopt
the following Jost normalization for the spatial spectral
problem in Eq.~\eqref{eq:akns}~\cite{Chen2006}:
\begin{subequations}\label{eq:jost-boundary}
\begin{align}
 \phi(x,k)&\sim e_2\e^{\ii kx},&
 \bphi(x,k)&\sim e_1\e^{-\ii kx},
 &&x\to+\infty,
 \label{eq:jost-plus}\\
 \psi(x,k)&\sim e_1\e^{-\ii kx},&
 \bpsi(x,k)&\sim -e_2\e^{\ii kx},
 &&x\to-\infty.
 \label{eq:jost-minus}
\end{align}
\end{subequations}
Here $e_1=(1,0)^T$ and $e_2=(0,1)^T$.
An overbar labels a complementary Jost solution or the
corresponding scattering quantity and does not, in general,
denote complex conjugation.
The minus sign in the asymptotics of $\bpsi$ is part of
the normalization used throughout.

For two solution columns $f$ and $g$ at the same spectral
parameter, define the bilinear Wronskian
$W(f,g)=f_1g_2-f_2g_1$.
Since $\operatorname{tr}U=0$, this Wronskian is independent
of $x$, with
$W(\bphi,\phi)=1$ and $W(\psi,\bpsi)=-1$.
For $k\in\R$, the scattering relations between the Jost
solutions and the associated scattering coefficients are
\begin{subequations}
\begin{align}
 \psi&=a\bphi+b\phi,\qquad
 \bpsi=-\ba\phi+\bb\bphi,
 \label{eq:scattering-relations}\\
 a&=W(\psi,\phi),\qquad
 b=W(\bphi,\psi),
 \label{eq:wronskians11}\\
 \ba&=W(\bpsi,\bphi),\qquad
 \bb=W(\bpsi,\phi),
 \label{eq:wronskians2}\\
 a\ba+b\bb&=1,\qquad
 R=\frac{b}{a},\qquad
 \bR=\frac{\bb}{\ba}.
 \label{eq:reflection-def}
\end{align}
\end{subequations}
Here $R$ and $\bR$ denote the reflection coefficients,
defined wherever their respective denominators are nonzero.
With the normalized Jost bases
$\mathcal J_-=(\psi,-\bpsi)$ and
$\mathcal J_+=(\bphi,\phi)$, the scattering relations
can be written in matrix form as
\begin{equation}
 \mathcal J_-=\mathcal J_+S(k),\qquad
 S(k)=
 \begin{pmatrix}
  a(k)&-\bb(k)\\
  b(k)&\ba(k)
 \end{pmatrix},
 \qquad
 \det S(k)=1.
 \label{eq:scattering-matrix}
\end{equation}

Under the compact reduction $r=-q^*$, the involution
$JU(x,k^*)^*J^{-1}=U(x,k)$, with
$J=\begin{psmallmatrix}0&1\\-1&0\end{psmallmatrix}$,
and the Jost boundary conditions imply
\begin{equation}
 \ba(k)=a(k)^*,\qquad
 \bb(k)=b(k)^*,\qquad
 |a(k)|^2+|b(k)|^2=1,\qquad
 \bR(k)=R(k)^*,
 \quad k\in\R.
 \label{eq:scattering-symmetry}
\end{equation}
Hence $S(k)\in SU(2)$, and its first column
$(a(k),b(k))^T$ can be represented by the two amplitudes
of a normalized single-qubit state for each real spectral
parameter.
This property connects the AKNS scattering formulation
to the quantum direct-scattering circuit.
The scattering coefficients are recovered from the circuit
after applying the Jost boundary-phase corrections described
in Sec.~\ref{sec:reflection-readout}.

We assume $a(k)\ne0$ on $\R$, so that the reflection
coefficient $R=b/a$ is well defined.
Since $a(k)$ is continuous and nonzero on the retained
compact spectral interval $I_k=[k_{\min},k_{\max}]$,
there exists a positive lower bound
\begin{equation}
 |a(k)|\ge a_*>0,\qquad k\in I_k.
 \label{eq:a-lower}
\end{equation}
This bound controls the sensitivity of the reflection
coefficient $R=b/a$ to numerical errors in the scattering
coefficients, as discussed in
Sec.~\ref{sec:reflection-readout}.

While the reflection coefficient on the real spectral
axis characterizes the continuous scattering data,
the zeros of the analytically continued scattering
coefficient determine the discrete eigenvalues.
Under the stated decay assumptions, $a(k)$ extends
analytically into the upper half-plane
$\C_+=\{k\in\C:\operatorname{Im}k>0\}$, while $\ba(k)$
is analytic in the lower half-plane $\C_-$.
We assume that the discrete spectrum in $\C_+$ consists
of finitely many simple zeros
$\{k_\nu\}_{\nu=1}^{N_b}$ of $a(k)$.
For pure-radiation data, the discrete set is empty,
$N_b=0$.
At each zero $k_\nu$, the Jost columns that decay at
opposite spatial infinities are linearly dependent,
and we define
\begin{subequations}\label{eq:norming}
\begin{align}
 \psi(x,k_\nu)&=b_\nu\phi(x,k_\nu),\\
 C_\nu&=-\frac{\ii b_\nu}{a'(k_\nu)},
\end{align}
\end{subequations}
where $a'(k)=\partial_k a(k)$ and $C_\nu$ is the
corresponding norming coefficient.
In the notation of Chen~\cite[Eq.~(6.3.44)]{Chen2006},
$C_\nu=c_\nu^2$, where $c_\nu$ is the normalization factor
for the bound-state eigenfunction $\phi(x,k_\nu)$.
The associated bilinear normalization identity is derived
in Appendix~\ref{app:norming}.

The compact reduction gives $\bk_\nu=k_\nu^*$ and
$\bC_\nu=-C_\nu^*$ for the complementary discrete data.
Consequently, the scattering data required for GLM
reconstruction consist of the reflection coefficient
$R(k)$ on the real spectral axis and the upper-half-plane
pairs $\{(k_\nu,C_\nu)\}_{\nu=1}^{N_b}$.

For the real mKdV flow, the additional restriction
$q=q^*$ implies that the reflection coefficient satisfies
$R(-k)=R(k)^*$ on $\R$ and that the upper-half-plane
discrete data are invariant under
$(k_\nu,C_\nu)\mapsto(-k_\nu^*,C_\nu^*)$.
In particular, purely imaginary discrete eigenvalues
have real norming coefficients.
These additional symmetry constraints are taken into
account when assembling the scattering data for real
mKdV reconstruction.

To distinguish spatial propagation on the real spectral
axis from the discrete eigenvalue problem, we write
the AKNS spatial spectral problem in
Eq.~\eqref{eq:akns} at fixed $t$ in eigenvalue form as
\begin{equation}
 \mathcal L\Phi=k\Phi,\qquad
 \mathcal L=\ii\sigma_3\partial_x-\ii\sigma_3Q.
 \label{eq:spectral-L}
\end{equation}
Although $\ii U(x,k)$ is Hermitian for real $k$,
the spectral operator $\mathcal L$ is generally
not self-adjoint.
The unitary spatial propagation on the real spectral
axis therefore does not directly provide a solution
to the discrete eigenvalue problem.
In the present hybrid implementation, the initial discrete
data $\{k_\nu,C_\nu(0)\}$ are computed classically using
a Chebyshev spectral calculation and matched
Jost/Wronskian evaluations~\cite{QLAX2026,Cui2024}.
The discrete eigenvalues remain fixed under the isospectral
flows, while the norming coefficients $C_\nu(t)$ are
updated classically according to their explicit time laws.

The definitions of the continuous and discrete scattering
data are common to the compatible AKNS flows considered here,
while their temporal evolution is determined by the
corresponding spectral dispersion $\Omega(k)$.
Section~\ref{sec:direct} develops the quantum circuits for
direct scattering and continuous-spectrum phase evolution,
together with the temporal updates of the discrete scattering
data.
The resulting scattering data enter the common GLM
formulation for inverse reconstruction in
Sec.~\ref{sec:inverse}.

\section{Quantum circuits for direct scattering and phase evolution}
\label{sec:direct}

Building on the AKNS scattering formulation established
in Sec.~\ref{sec:formulation}, we develop a common quantum
circuit for direct scattering and flow-dependent quantum
phase circuits for the temporal evolution of the reflection
coefficient.
The discrete eigenvalues and initial norming coefficients
are computed classically, and the latter are evolved
according to the spectral dispersion of the selected flow.
The resulting continuous and discrete scattering data
enter the GLM reconstruction in Sec.~\ref{sec:inverse}.

\subsection{Midpoint Strang circuits for spatial propagation}
\label{sec:spatial-circuit}

Under the compact reduction~\eqref{eq:reduction},
the spatial spectral problem in Eq.~\eqref{eq:akns}
at $t=0$ can be written, for real $k$, as
\begin{equation}
 \ii\Phi_x=H(x,k)\Phi,\qquad
 H=\ii U
 =k\sigma_3-\operatorname{Im}q_0(x)\,\sigma_1
             -\operatorname{Re}q_0(x)\,\sigma_2,
 \qquad H^\dagger=H.
 \label{eq:spatial-hamiltonian}
\end{equation}
The Hamiltonian consists of a spectral term proportional
to $k$ and two potential-dependent terms determined by
the initial potential $q_0(x)$.
This decomposition allows the spatial propagator to be
approximated using rotations about the three Pauli axes.
The initial potential supplies classical parameters for
these rotations, while the target qubit encodes the two
components of the Jost solution.

We divide the truncated spatial interval $[-L,L]$ into
$N_s$ uniform slices, with
\begin{equation*}
 h_x=\frac{2L}{N_s},\qquad
 x_i=-L+ih_x,\qquad
 q_i=q_0(x_i+h_x/2),
 \quad i=0,\ldots,N_s-1.
\end{equation*}
Within each slice, the Hamiltonian is approximated by its
value at the midpoint.

Using the rotation convention
$R_\alpha(\vartheta)=\exp(-\ii\vartheta\sigma_\alpha/2)$,
$\alpha\in\{x,y,z\}$, we define
\begin{equation*}
 \theta_{x,i}=-2h_x\operatorname{Im}q_i,\qquad
 \theta_{y,i}=-2h_x\operatorname{Re}q_i.
\end{equation*}
To improve the accuracy of spatial propagation relative
to the first-order Lie--Trotter splitting adopted
in~\cite{QLAX2026}, we construct a symmetric midpoint
Strang step~\cite{Strang1968}.
The midpoint Strang step and the Lie--Trotter baseline
considered in this work are
\begin{subequations}\label{eq:spatial-step}
\begin{align}
 U_i^{(2)}(k)
 &=R_y\!\left(\frac{\theta_{y,i}}{2}\right)
   R_x\!\left(\frac{\theta_{x,i}}{2}\right)
   R_z(2kh_x)
   R_x\!\left(\frac{\theta_{x,i}}{2}\right)
   R_y\!\left(\frac{\theta_{y,i}}{2}\right),
 \label{eq:spatial-strang}\\
 U_i^{(1)}(k)
 &=R_z(2kh_x)R_x(\theta_{x,i})R_y(\theta_{y,i}).
 \label{eq:spatial-lie}
\end{align}
\end{subequations}
Matrix factors act from right to left.
Both splittings use identical midpoint potential samples,
so their comparison isolates the effect of operator
splitting.
The symmetric ordering in Eq.~\eqref{eq:spatial-strang}
is chosen to achieve second-order accuracy while retaining
a single full spectral rotation per spatial slice.
As shown below, this ordering avoids increasing the number
of rotations controlled by the spectral register relative
to Lie--Trotter splitting.

For sufficiently smooth $q_0$, both the midpoint
approximation of the Hamiltonian and the symmetric
operator splitting have local propagator errors of
$O(h_x^3)$.
The local propagator error of the Lie--Trotter step is
generally $O(h_x^2)$.
Since both the exact and numerical slice propagators
are unitary for real $k$, the local errors accumulate
over $N_s$ slices without amplification by the
preceding or subsequent propagators. Consequently, the ordered midpoint Strang and Lie--Trotter
products approximate the exact propagator on the fixed
interval $[-L,L]$ with operator-norm errors of $O(h_x^2)$
and $O(h_x)$, respectively, uniformly for $k$ in a fixed
bounded real interval.
Truncating the full-line scattering problem to $[-L,L]$
introduces a separate error.
If the midpoint values of $q_0$ are obtained by interpolation,
a uniform $O(h_x^2)$ interpolation error suffices to preserve
second-order convergence of the Strang product.

The preceding construction describes spatial propagation
for a single spectral parameter.
To perform direct scattering over multiple spectral nodes
within a common quantum circuit, we encode the spectral
index in a quantum register.
We sample the half-open real spectral interval
$[k_{\min},k_{\max})$ on a uniform grid with spacing
$\Delta k=(k_{\max}-k_{\min})/N_k$.
The spectral nodes $k_l$ and the binary expansion of
the grid index $l$ are given by
\begin{equation}
 k_l=k_{\min}+l\Delta k,~
 l=0,\ldots,N_k-1,~ N_k=2^m,~
 l=\sum_{s=0}^{m-1}2^s l_s,
 ~l_s\in\{0,1\}.
 \label{eq:spectral-grid}
\end{equation}
An $m$-qubit register $A$ encodes the spectral index $l$,
while the target qubit $T$ carries the corresponding
two-component amplitudes.
The potential-dependent rotations act only on $T$,
whereas the spectral rotation depends on the value of
$k_l$ encoded in $A$.
The spectral rotation is therefore implemented jointly
on $A\otimes T$ by
\begin{equation}
 \begin{aligned}
 U_z
 &=\sum_{l=0}^{N_k-1}\ket{l}\!\bra{l}_A
   \otimes R_z(2k_lh_x)\\
 &=\bigl(I_A\otimes R_z(2k_{\min}h_x)\bigr)
   \prod_{s=0}^{m-1}\Lambda_s[R_z(\varphi_s)],
 \qquad
 \varphi_s=2^{s+1}\Delta k\,h_x.
 \end{aligned}
 \label{eq:spectral-rotation}
\end{equation}
Here $I_A$ is the identity operator on register $A$,
$\Lambda_s$ denotes control on the $s$th spectral bit,
and all factors in the product commute.
Thus, the spectral rotation over $N_k=2^m$ spectral
nodes is implemented using one unconditional rotation
and $m$ controlled rotations.
Together with the potential rotations on $T$, this gives
the joint slice operation and the ordered spatial product
\begin{equation*}
 \begin{aligned}
 \mathcal U_i^{(p)}
 &=\sum_{l=0}^{N_k-1}\ket{l}\!\bra{l}_A
   \otimes U_i^{(p)}(k_l),\\
 \mathcal P_{N_s}^{(p)}(k_l)
 &=U_{N_s-1}^{(p)}(k_l)\cdots U_0^{(p)}(k_l),
 \qquad p\in\{1,2\}.
 \end{aligned}
\end{equation*}

The spatial circuit is common to the compatible AKNS
flows identified in Sec.~\ref{sec:unitary-flows}, provided
that the initial potential is admissible for the flows
being considered and that the same spatial and spectral
grids are used.
For real mKdV, $q_i$ is real and the $R_x$ rotations
are identities.
The Strang step therefore reduces to
\begin{equation*}
 U_{i,\mathrm{mKdV}}^{(2)}(k_l)
 =R_y\!\left(\frac{\theta_{y,i}}{2}\right)
  R_z(2k_lh_x)
  R_y\!\left(\frac{\theta_{y,i}}{2}\right).
\end{equation*}
This simplification follows directly from the real-valued
restriction on the potential and does not require a
different spatial circuit construction.

\begin{figure}[!htbp]
  \centering
  \captionsetup[subfigure]{
    position=top,
    justification=raggedright,
    singlelinecheck=false,
    skip=3pt
  }
  \begin{subfigure}{\linewidth}
    \centering
    \caption{Midpoint Strang (second order)}
    \label{fig:spatial-strang-panel}
    \includegraphics[width=\linewidth]{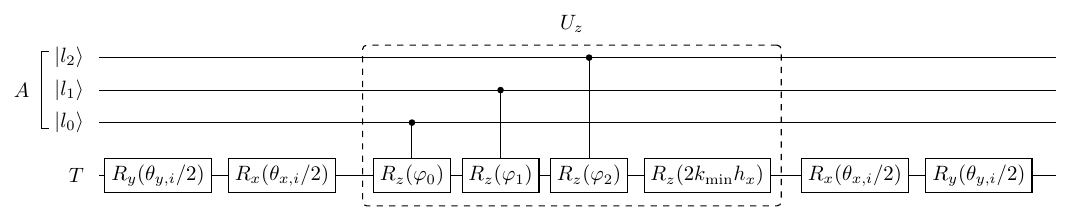}
  \end{subfigure}
  \par\medskip
  \begin{subfigure}{\linewidth}
    \centering
    \caption{Lie--Trotter baseline (first order)}
    \label{fig:spatial-lie-panel}
    \includegraphics[width=\linewidth]{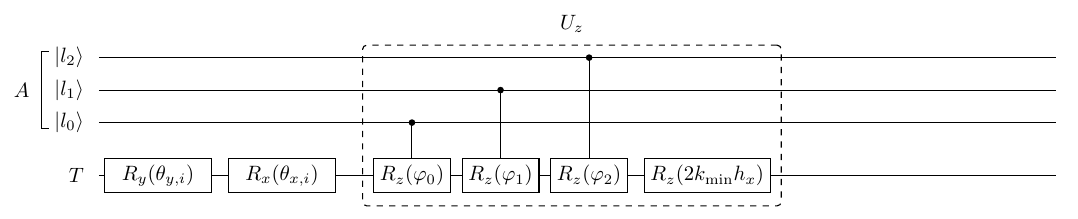}
  \end{subfigure}
  \caption{Single-slice spatial circuits for AKNS direct scattering
  with a three-qubit spectral register. Gates are applied from left
  to right. In both panels, the dashed box encloses the common
  spectral rotation block $U_z$ defined in
  Eq.~\eqref{eq:spectral-rotation}.}
  \label{fig:spatial-splittings}
\end{figure}

Figure~\ref{fig:spatial-splittings} compares the midpoint
Strang circuit with the Lie--Trotter baseline for $m=3$,
using identical midpoint potential samples and the same
spectral-rotation block $U_z$.
For a general complex-valued potential, the Lie--Trotter
and midpoint Strang circuits contain $m+3$ and $m+5$
high-level rotation operations per spatial slice,
respectively, before identity gates are omitted or
adjacent rotations are combined.
The two additional rotations in the Strang circuit
are potential-dependent rotations acting only on the
target qubit.
In particular, both circuits use the same $m$ controlled
spectral rotations per slice.
Thus, the midpoint Strang circuit achieves second-order
accuracy in the spatial propagator while retaining
the $O(N_s m)$ high-level rotation count and the
$m+1$ logical qubits of the Lie--Trotter circuit,
without introducing additional propagation ancillas.
These resource counts apply to spatial propagation
and exclude native-gate decomposition, angle synthesis,
and scattering-data recovery.
Table~\ref{tab:direct-scattering-resources} reports
construction and statevector simulation times for the
four reflectionless benchmarks.
The Jost boundary preparation and phase corrections
needed to recover the scattering data are described in
Sec.~\ref{sec:reflection-readout}.

\subsection{Jost boundary phases and scattering-data recovery}
\label{sec:reflection-readout}

The spatial circuits developed in
Sec.~\ref{sec:spatial-circuit} approximate the propagation
of the auxiliary state over the truncated spatial interval.
To recover the initial scattering coefficients defined in
Sec.~\ref{sec:scattering}, this propagation needs to be
combined with the Jost boundary normalization.
For the initial potential $q_0$ and each real spectral
node $k_l$, we prepare the left Jost phase at $x_-=-L$
and remove the free propagation phases at $x_+=L$.
The same boundary operations are used for midpoint Strang
($p=2$) and Lie--Trotter ($p=1$) propagation.

Starting from a uniform spectral superposition and the
target state $\ket{0}_T$, we encode the left Jost condition as
\begin{equation}
 \ket{\Psi_-}
 =\frac{1}{\sqrt{N_k}}\sum_{l=0}^{N_k-1}
 e^{-\ii k_lx_-}\ket{l}_A\ket{0}_T.
 \label{eq:initial-state}
\end{equation}
Using the binary grid of Eq.~\eqref{eq:spectral-grid},
the left Jost phase can be factorized as
\begin{equation}
 e^{-\ii k_lx_-}
 =e^{-\ii k_{\min}x_-}
 \prod_{s=0}^{m-1}e^{-\ii 2^sl_s\Delta k\,x_-}.
 \label{eq:left-phase-factorization}
\end{equation}
The bit-dependent phases are implemented by
$P(\beta_s)=\operatorname{diag}(1,e^{\ii\beta_s})$
on bit $l_s$, with $\beta_s=-2^s\Delta k\,x_-$.
The remaining factor $e^{-\ii k_{\min}x_-}$ is common
to all spectral components and can be omitted from the
quantum circuit as a global phase.
We write the implemented input as
$\gamma_-\ket{\Psi_-}$, where $\gamma_-=1$ if the
common factor $e^{-\ii k_{\min}x_-}$ is retained and
$\gamma_-=e^{\ii k_{\min}x_-}$ if it is omitted.
This factor is accounted for when recovering the
individual scattering coefficients.

At the right boundary, the scattering relation in
Eq.~\eqref{eq:scattering-relations} gives
\begin{equation*}
 \psi(x_+,k_l)\simeq
 \begin{pmatrix}
  a(k_l)e^{-\ii k_lx_+}\\
  b(k_l)e^{\ii k_lx_+}
 \end{pmatrix}.
\end{equation*}
The two components contain different free propagation
phases, which need to be removed to recover the
Jost-normalized scattering coefficients.
This is accomplished by the boundary-phase correction
operator
\begin{equation}
 U_{\mathrm{corr}}
 =\sum_{l=0}^{N_k-1}\ket{l}\!\bra{l}_A
  \otimes e^{\ii k_lx_+\sigma_3}
 =\sum_{l=0}^{N_k-1}\ket{l}\!\bra{l}_A
  \otimes R_z(-2k_lx_+).
 \label{eq:endpoint-correction}
\end{equation}
This operator uses the factorization of
Eq.~\eqref{eq:spectral-rotation} with $h_x$ replaced by
$-x_+$.
Without this correction, the ratio of the two components
would retain the additional phase factor
$e^{2\ii k_lx_+}$ and would therefore not give the
reflection coefficient defined in
Eq.~\eqref{eq:reflection-def}.

Combining the left Jost normalization, spatial propagation,
and right boundary-phase correction gives the numerical
scattering matrix for the truncated potential,
\begin{equation}
 T_{N_s}^{(p)}(k_l)
 =e^{\ii k_lx_+\sigma_3}
  \mathcal P_{N_s}^{(p)}(k_l)
  e^{-\ii k_lx_-\sigma_3}
 \simeq S(k_l).
 \label{eq:transfer}
\end{equation}
Its approximation to the full-line scattering matrix
$S(k_l)$ defined in Eq.~\eqref{eq:scattering-matrix}
includes spatial-discretization and finite-boundary
truncation errors~\cite{Vaibhav2018Truncation}.
At the ideal-gate level, $T_{N_s}^{(p)}\in SU(2)$,
and $q_0=0$ gives $T_{N_s}^{(p)}=I$ for either splitting.
Defining $a_l^{(p)}=[T_{N_s}^{(p)}(k_l)]_{11}$ and
$b_l^{(p)}=[T_{N_s}^{(p)}(k_l)]_{21}$, the implemented
scattering state is
\begin{equation}
 \ket{\Psi_{\mathrm{sc}}^{(p)}}
 =U_{\mathrm{corr}}\,
   \mathcal U_{N_s-1}^{(p)}\cdots\mathcal U_0^{(p)}
   \bigl(\gamma_-\ket{\Psi_-}\bigr)
 =\frac{\gamma_-}{\sqrt{N_k}}
   \sum_{l=0}^{N_k-1}\ket{l}_A
   \bigl(a_l^{(p)}\ket{0}_T+b_l^{(p)}\ket{1}_T\bigr).
 \label{eq:scattering-state}
\end{equation}
Equation~\eqref{eq:scattering-state} holds exactly for
the ideal circuit, while $a_l^{(p)}$ and $b_l^{(p)}$
approximate the full-line scattering coefficients
$a(k_l)$ and $b(k_l)$, respectively, according to
Eq.~\eqref{eq:transfer}.
The resulting state thus encodes the two scattering
coefficients associated with each spectral node in the
corresponding target-qubit amplitudes.

\begin{figure}[!htbp]
 \centering
 \includegraphics[width=\linewidth]{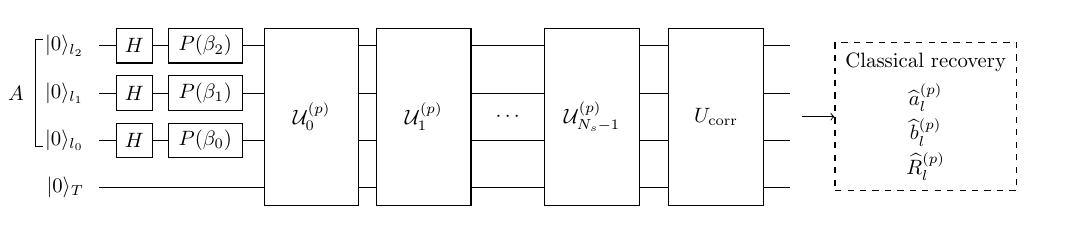}
 \caption{Boundary-phase preparation and scattering-data recovery
 for $m=3$, with $p=2$ for Strang and $p=1$ for Lie--Trotter
 propagation. The dashed box denotes classical recovery of
 $\widehat a_l^{(p)}$, $\widehat b_l^{(p)}$, and
 $\widehat R_l^{(p)}$ from ideal statevector amplitudes through
 Eq.~\eqref{eq:reflection-readout}, including the normalization
 and common-phase corrections.}
 \label{fig:scattering-readout-circuit}
\end{figure}

Let $\alpha_{l,\tau}^{(p)}
=\bra{l}_A\bra{\tau}_T\ket{\Psi_{\mathrm{sc}}^{(p)}}$,
$\tau\in\{0,1\}$, denote the computational-basis amplitudes
of the scattering state.
The Jost-normalized scattering data are recovered as
\begin{equation}
 \widehat a_l^{(p)}
 =\frac{\sqrt{N_k}}{\gamma_-}\alpha_{l,0}^{(p)},\qquad
 \widehat b_l^{(p)}
 =\frac{\sqrt{N_k}}{\gamma_-}\alpha_{l,1}^{(p)},\qquad
 \widehat R_l^{(p)}
 =\frac{\widehat b_l^{(p)}}{\widehat a_l^{(p)}}
 =\frac{\alpha_{l,1}^{(p)}}{\alpha_{l,0}^{(p)}}.
 \label{eq:reflection-readout}
\end{equation}
The factor $\sqrt{N_k}/\gamma_-$ restores the Jost
normalization of the individual scattering coefficients.
Since this factor is common to both coefficients, it
cancels in their ratio.
The reflection coefficient can therefore be recovered
from the ratio of the corresponding statevector amplitudes
without an additional common-phase correction.

In the present numerical implementation, the complex
amplitudes are extracted directly from the ideal statevector
without shot sampling.
On quantum hardware, recovery of the reflection
coefficients would require additional measurements
and estimation procedures, while recovery of the
individual scattering coefficients with their
Jost-normalized phases would also require an
appropriate phase reference.
In particular, explicit recovery of the reflection coefficients
over the full spectral grid requires $N_k$ complex output
values.
The spatial circuit resource counts in
Sec.~\ref{sec:spatial-circuit} therefore do not represent
the total computational cost of scattering-data recovery.

The relation
$|\widehat a_l^{(p)}|^2+|\widehat b_l^{(p)}|^2\simeq1$
provides a circuit-consistency check corresponding to
the scattering symmetry in Eq.~\eqref{eq:scattering-symmetry}.
However, preservation of this relation does not guarantee
the accuracy of the individual scattering coefficients,
since both spatial splittings are unitary at the ideal-gate
level.
Their accuracy is assessed separately against independent
scattering references.

To relate the accuracy of the spatial propagator to that
of the recovered reflection coefficient, we use the positive
lower bound $a_*$ introduced in Eq.~\eqref{eq:a-lower}.
For $a_l=a(k_l)$ and $b_l=b(k_l)$, the assumptions
$|a_l|\ge a_*$ and $|\widehat a_l^{(p)}-a_l|\le a_*/2$
imply
\begin{equation}
 \left|\widehat R_l^{(p)}-R(k_l)\right|
 \le \frac{2|\widehat b_l^{(p)}-b_l|}{a_*}
 +\frac{2|b_l|\,|\widehat a_l^{(p)}-a_l|}{a_*^2}.
 \label{eq:reflection-error}
\end{equation}
The inverse powers of $a_*$ in this bound show how errors
in the scattering coefficients can be amplified when
$|a_l|$ is small.
For a fixed truncation interval, an analogous bound with
the exact truncated scattering coefficients transfers the
convergence order of the spatial propagator to the
spatial-discretization error of the reflection coefficient,
provided that the corresponding denominator remains
bounded away from zero.
The midpoint Strang circuit therefore provides second-order
accuracy in this contribution to the reflection-coefficient
error, while the finite-boundary truncation error remains
a separate contribution.

Figure~\ref{fig:scattering-readout-circuit} summarizes
the direct-scattering circuit, including the Jost boundary
operations and the recovery of the initial scattering
data on the real spectral axis.
For the temporal evolution considered in
Sec.~\ref{sec:time}, the corrected scattering state in
Eq.~\eqref{eq:scattering-state} can be evolved directly
by a quantum phase circuit before the time-dependent
reflection coefficient is recovered for GLM reconstruction.

\subsection{Temporal evolution of scattering data}
\label{sec:time}

The direct-scattering circuit provides the initial
scattering state, which is common to compatible AKNS
flows for a fixed admissible initial potential and fixed
spatial and spectral grids.
We now incorporate the temporal evolution specific to
each flow through its spectral dispersion $\Omega(k)$.
With the Jost conventions of Sec.~\ref{sec:scattering}
and $V_\infty=\ii\Omega(k)\sigma_3$, the isospectral
evolution derived in Appendix~\ref{app:flows} is
\begin{subequations}\label{eq:spectral-time}
\begin{align}
 a(k,t)&=a(k,0),&
 R(k,t)&=R(k,0)e^{-2\ii\Omega(k)t},
 \label{eq:spectral-time-cont}\\
 k_\nu(t)&=k_\nu(0),&
 C_\nu(t)&=C_\nu(0)e^{-2\ii\Omega(k_\nu)t}.
 \label{eq:spectral-time-disc}
\end{align}
\end{subequations}
Here $R(k,t)$ is evaluated on the real spectral axis,
and $k_\nu\in\C_+$ denotes a simple discrete eigenvalue.
For the benchmark flows, Table~\ref{tab:flows} gives
\begin{equation}
 \Omega_{\mathrm{NLS}}(k)=2k^2,\qquad
 \Omega_{\mathrm{mKdV}}(k)=-4k^3.
 \label{eq:flow-dispersions}
\end{equation}

Since $\Omega(k_l)$ is real, the temporal evolution factor
of the reflection coefficient has unit modulus.
It can therefore be implemented by the unitary operator
\begin{equation}
 U_{\mathrm{evo}}(t)
 =\sum_{l=0}^{N_k-1}\ket{l}\!\bra{l}_A
  \otimes P[-2\Omega(k_l)t],\qquad
 P(\vartheta)=\operatorname{diag}(1,e^{\ii\vartheta}).
 \label{eq:phase-circuit}
\end{equation}
Acting on the corrected initial scattering state of
Eq.~\eqref{eq:scattering-state}, this operator gives
\begin{equation}
 \begin{aligned}
 \ket{\Psi_{\mathrm{sc}}^{(p)}(t)}
 &=U_{\mathrm{evo}}(t)\ket{\Psi_{\mathrm{sc}}^{(p)}(0)}\\
 &=\frac{\gamma_-}{\sqrt{N_k}}
 \sum_{l=0}^{N_k-1}\ket{l}_A
 \bigl[a_l^{(p)}\ket{0}_T
 +b_l^{(p)}e^{-2\ii\Omega(k_l)t}\ket{1}_T\bigr].
 \end{aligned}
 \label{eq:time-evolved-scattering-state}
\end{equation}
Here $a_l^{(p)}$, $b_l^{(p)}$, and $\gamma_-$ retain their
definitions from Eq.~\eqref{eq:scattering-state}.
The phase acts only on the $\ket{1}_T$ component,
leaving $a_l^{(p)}$ unchanged and implementing the
time evolution of the reflection coefficient through
the relative phase between the two target-qubit amplitudes.
For fixed admissible initial data and fixed grids,
the spatial circuit and the scattering-state representation
remain unchanged across compatible AKNS flows.
Their different continuous-spectrum time evolutions
are incorporated through $\Omega(k)$ in
Eq.~\eqref{eq:phase-circuit}.
Moreover, the temporal operator can be applied directly
at any prescribed time $t$ without advancing through
intermediate physical-time steps.

To construct the temporal phase circuit, we exploit
the binary representation of the spectral nodes in
Eq.~\eqref{eq:spectral-grid}.
Consider a polynomial spectral dispersion of degree
$d_\Omega$ with real coefficients,
\begin{equation*}
 \Omega(k)=\sum_{j=0}^{d_\Omega}c_jk^j,
 \qquad c_j\in\R.
\end{equation*}
Substituting the binary expansion of $k_l$ into the
phase angle $-2\Omega(k_l)t$ and using the identity
$l_s^n=l_s$ for positive integers $n$, we can express
the phase angle as a multilinear polynomial in the
spectral bits,
\begin{equation*}
 -2\Omega(k_l)t
 =
 \sum_{\substack{B\subseteq\{0,\ldots,m-1\}\\
                 |B|\le d_\Omega}}
 \zeta_B(t)\prod_{s\in B}l_s,
\end{equation*}
where $\zeta_B(t)$ is the coefficient associated with
the subset $B$, and the product over the empty set
is defined as one.
Each term in this expansion can be implemented by
a phase gate on $T$ controlled by the spectral bits
in $B$.
The term corresponding to the empty set is implemented
by an unconditional phase gate.
All these gates commute because they are diagonal in
the computational basis.

Consequently, the number of high-level phase gates
required to implement a polynomial spectral dispersion
of degree $d_\Omega$ is bounded above by
\begin{equation*}
 \sum_{j=0}^{\min(d_\Omega,m)}
 \binom{m}{j}
 =O(m^{d_\Omega}),
\end{equation*}
for fixed $d_\Omega$.
The resulting circuit implements
Eq.~\eqref{eq:phase-circuit} exactly at the ideal-gate
level.
This construction provides a common approach to
implementing the continuous-spectrum time evolution
of compatible AKNS flows with different polynomial
spectral dispersions, including the higher-order
homogeneous flows described in Appendix~\ref{app:flows}.
The gate count refers to high-level phase gates and
excludes native-gate decomposition and angle-synthesis
costs.

For the focusing NLS and real mKdV equations, the
general construction reduces to quadratic and cubic
phase circuits, respectively.
On the binary grid of Eq.~\eqref{eq:spectral-grid},
the NLS phase angle $-4tk_l^2$ requires phase gates
controlled on at most two spectral bits, whereas
the mKdV phase angle $8tk_l^3$ requires phase gates
controlled on at most three spectral bits.
The corresponding decompositions contain $O(m^2)$
and $O(m^3)$ high-level phase gates, respectively.
Relative to the quadratic phase construction for
NLS, the cubic phase construction introduces terms
involving products of three distinct spectral bits.
These terms are implemented by triply controlled
phase gates without changing the scattering-state
representation or the spatial circuit.
The explicit angles, operator factorizations, and gate
counts are given in Appendix~\ref{app:temporal-phase-synthesis}.

The same construction also applies to the mixed flow
in Eq.~\eqref{eq:mixed}, whose spectral dispersion
is given in Table~\ref{tab:flows} by
$\Omega(k)=2\alpha k^2-4\beta k^3$.
Its temporal phase angles can be obtained by combining
the quadratic and cubic phase angles with coefficients
$\alpha$ and $\beta$, respectively.
The circuit therefore requires at most three spectral
bits as controls and $O(m^3)$ high-level phase gates.

\begin{figure}[!htbp]
 \centering
 \captionsetup[subfigure]{position=top,
   justification=raggedright,singlelinecheck=false,skip=3pt}

 \begin{subfigure}{\linewidth}
  \centering
  \caption{Focusing NLS: $P(-4tk_l^2)$}
  \label{fig:temporal-nls-panel}
  \includegraphics[width=\linewidth]{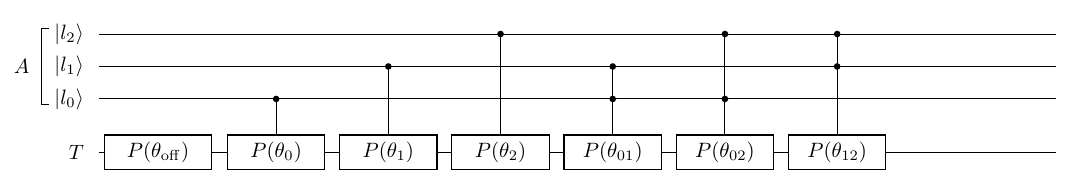}
 \end{subfigure}

 \par\medskip

 \begin{subfigure}{\linewidth}
  \centering
  \caption{Real mKdV: $P(8tk_l^3)$}
  \label{fig:temporal-mkdv-panel}
  \includegraphics[width=\linewidth]{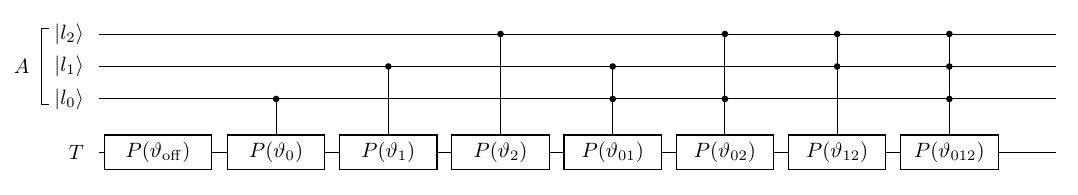}
 \end{subfigure}

 \caption{Continuous-spectrum temporal phase circuits for $m=3$.
 Register $A$ encodes $l=l_0+2l_1+4l_2$, and target qubit $T$
 carries the two scattering components.
 The gates $P(\zeta)=\operatorname{diag}(1,e^{\ii\zeta})$
 act on $T$, with filled dots indicating controls on
 $\lvert1\rangle$.
 The gate angles are given in
 Appendix~\ref{app:temporal-phase-synthesis}.}
 \label{fig:temporal-evolution-circuit}
\end{figure}

Figure~\ref{fig:temporal-evolution-circuit} illustrates
the quadratic and cubic phase circuits for $m=3$,
containing seven high-level phase gates for NLS and
eight for real mKdV before identity gates are omitted.
The numerical validation in this work focuses on these
two representative flows.

Unlike the continuous scattering data on the real
spectral axis, the discrete scattering data are associated
with complex spectral parameters.
The discrete eigenvalues remain fixed, and their norming
coefficients evolve according to
Eq.~\eqref{eq:spectral-time-disc}.
At a complex eigenvalue, the temporal evolution factor
may change both the magnitude and the phase of the
norming coefficient, since
\begin{equation}
 \left|e^{-2\ii\Omega(k_\nu)t}\right|
 =e^{2t\operatorname{Im}\Omega(k_\nu)}.
 \label{eq:discrete-modulus}
\end{equation}
Thus, the evolution of the discrete scattering data
cannot in general be represented by the unitary
phase operator in Eq.~\eqref{eq:phase-circuit}.
Consistent with the classical computation of the initial
discrete data described in Sec.~\ref{sec:scattering},
we also update the norming coefficients classically
using Eq.~\eqref{eq:spectral-time-disc}.
The symmetry constraints of Sec.~\ref{sec:scattering}
are enforced when assembling the inverse-scattering data.

In the primary \emph{quantum-update mode}, each
requested time uses a prepared initial scattering state
followed by $U_{\mathrm{evo}}(t)$.
The recovery formula in Eq.~\eqref{eq:reflection-readout}
is then applied to the time-dependent output amplitudes
to obtain $\widehat R_l^{(p)}(t)$.
At the ideal-gate level, the phase update preserves
$|\widehat a_l^{(p)}|$, $|\widehat b_l^{(p)}|$, and
$|\widehat R_l^{(p)}|$.

As an alternative, the optional \emph{cached-data mode}
updates the previously recovered $\widehat R_l^{(p)}(0)$
classically using Eq.~\eqref{eq:spectral-time-cont}.
For the same initial scattering coefficients, the two
modes yield identical time-dependent reflection
coefficients at the ideal-gate level, since they
implement the same spectral evolution law.
These two updates are alternatives and are not applied
successively to the same reflection data.
Both modes use the same classically evolved discrete
data and supply the GLM reconstruction in
Sec.~\ref{sec:inverse}.

For exact reflectionless data, $R(k,0)=b(k,0)=0$, so
$U_{\mathrm{evo}}(t)$ acts as the identity on the exact
scattering state.
The soliton time dependence is then carried by the
norming coefficients $C_\nu(t)$.
Any numerical reflection generated by the direct-scattering
approximation is still evolved and retained in the GLM
input, as specified in Sec.~\ref{sec:glm}.
To assess the temporal phase circuit through its contribution
to the physical-field evolution, we therefore also consider
initial data with nonzero reflection.
The pure-radiation and soliton--radiation cases for real
mKdV in Sec.~\ref{sec:mkdv-radiation} assess the cubic
continuous-spectrum evolution through the reconstructed
radiation field.
The NLS benchmarks are reflectionless and therefore do not
provide a nonzero-reflection reconstruction test of the
quadratic phase circuit.

\section{Reconstruction of physical fields and hybrid quantum workflow}
\label{sec:inverse}

The continuous scattering data obtained in
Secs.~\ref{sec:reflection-readout} and~\ref{sec:time},
together with the classically computed discrete eigenvalues
and evolved norming coefficients, define a common GLM
inverse problem for the compatible AKNS flows considered here.
Their different temporal evolutions enter through the
scattering data without changing the inverse scattering
formulation.
We describe the GLM discretization, its solution using QSVT,
and the recovery of the physical field before assembling
these steps into the complete HQ-IST workflow.

\subsection{GLM reconstruction and physical-field recovery}
\label{sec:glm}

At fixed $t$, the inverse scattering data consist of the
reflection coefficient $R(k,t)$ on the real spectral axis
and the discrete pairs $\{(k_\nu,C_\nu(t))\}_{\nu=1}^{N_b}$
defined in Sec.~\ref{sec:scattering}.
The Marchenko kernel and its numerical approximation are
\begin{subequations}\label{eq:glm-kernel}
\begin{align}
 F(s,t)
 &=\frac{1}{2\pi}\int_{\mathbb R}
     R(k,t)e^{\mathrm{i}ks}\,\mathrm{d}k
   +\sum_{\nu=1}^{N_b} C_\nu(t)e^{\mathrm{i}k_\nu s},
 \label{eq:glm-kernel-1}\\
 F_{\mathrm{num}}(s,t)
 &=\frac{1}{2\pi}\sum_{l=0}^{N_k-1}
     w_l\widehat R_l(t)e^{\mathrm{i}k_ls}
   +\sum_{\nu=1}^{N_b}\widehat C_\nu(t)
     e^{\mathrm{i}\widehat k_\nu s}.
 \label{eq:glm-kernel-2}
\end{align}
\end{subequations}
Here $w_l$ denotes the quadrature weight associated with
the real spectral node $k_l$.
In the quantum-update mode described in Sec.~\ref{sec:time},
the first term of $F_{\mathrm{num}}$ incorporates the
continuous scattering data obtained through quantum direct
scattering and temporal phase evolution, while the second
term incorporates the classically computed and evolved
discrete scattering data.
Their combination allows solitons and radiation to be
reconstructed within the same inverse scattering formulation.
For pure radiation, $N_b=0$, whereas for exact reflectionless
data, $R=0$.
The numerical reconstruction retains any reflection generated
by the direct-scattering approximation.

Under the compact reduction $r=-q^*$, inverse scattering
reduces to a pair of coupled linear integral equations for
the unknown kernel components $B_1(x,u;t)$ and $B_2(x,u;t)$.
In the shifted coordinate $u\geq 0$, the right GLM equations
are~\cite{AblowitzSegur1981,QLAX2026}
\begin{subequations}\label{eq:glm-equations}
\begin{align}
 B_1(x,u;t)
 &-\int_0^\infty F(2x+u+v,t)B_2(x,v;t)\,\mathrm{d}v=0,
 \label{eq:glm-first}\\
 B_2(x,u;t)
 &+\int_0^\infty F(2x+u+v,t)^*B_1(x,v;t)\,\mathrm{d}v
 =-F(2x+u,t)^* .
 \label{eq:glm-second}
\end{align}
\end{subequations}
The physical field is recovered at $u=0$ through
$q(x,t)=2B_2(x,0;t)$.
These equations are common to the compatible AKNS flows
considered here, with their different temporal evolutions
incorporated through the scattering data in
Eq.~\eqref{eq:spectral-time}.

For numerical reconstruction at an output position $x_j$,
we replace $F$ by $F_{\mathrm{num}}$ and truncate the
integrals to $[0,Y]$.
Let $u_p$, $p=0,\ldots,n-1$, denote the system nodes, and let
$D=\operatorname{diag}(d_0,\ldots,d_{n-1})$ be the diagonal
matrix of quadrature weights.
An additional evaluation node, if included, has zero
quadrature weight.
Define
\[
 (H_j)_{pr}=F_{\mathrm{num}}(2x_j+u_p+u_r,t),\qquad
 (f_j)_p=F_{\mathrm{num}}(2x_j+u_p,t).
\]
With $(B_{a,j})_p=B_a(x_j,u_p;t)$ for $a=1,2$,
collocation gives
\begin{equation}
 A_jB_j=h_j,\qquad
 A_j=\begin{pmatrix} I_n&-H_jD\\ H_j^*D&I_n\end{pmatrix},\quad
 B_j=\begin{pmatrix}B_{1,j}\\ B_{2,j}\end{pmatrix},\quad
 h_j=\begin{pmatrix}0\\-f_j^*\end{pmatrix}.
 \label{eq:glm-system}
\end{equation}
Here $*$ denotes entrywise complex conjugation, and
the dependence of the local system on $t$ is suppressed
for notational simplicity.

The matrix $A_j$ is generally non-Hermitian, and its
numerical conditioning depends on the scattering data
and GLM discretization.
Before applying QSVT, we use classical preconditioning
and coordinate scaling where required.
Let $\mathsf A_j\xi_j=\mathsf h_j$ denote the equivalent
local system in the coordinates used for preconditioning,
with $B_j=\mathcal R_j(\xi_j)$ defining the recovery map
to the physical collocation coordinates.
For an invertible left preconditioner $P_j$ and an
invertible coordinate scaling matrix $S_j$, we define
\[
P_j\mathsf A_j S_j y_j=P_j\mathsf h_j,\qquad \xi_j=S_jy_j.
\]

After any additional row scaling specified in Appendix~\ref{app:numerical-settings},
we denote the system supplied to QSVT by $M_j y_j=g_j$.
The physical collocation variables are recovered as
$B_j=\mathcal U_j(y_j)=\mathcal R_j(S_j y_j)$.
When the collocation coordinates are used directly,
$\mathsf A_j=A_j$, $\mathsf h_j=h_j$, and
$\mathcal R_j$ is the identity map.

For benchmarks containing discrete eigenvalues, we use
a discrete-spectrum-based left preconditioner
$P_j=A_{d,j}^{-1}$, where $A_{d,j}$ is formed using only
the computed discrete scattering data in the coordinates
used for preconditioning.
The preconditioned operator satisfies
\[
 P_j\mathsf A_j
 =I+A_{d,j}^{-1}(\mathsf A_j-A_{d,j}).
\]
For exactly reflectionless input with
$\mathsf A_j=A_{d,j}$, the preconditioned operator
reduces to the identity before coordinate scaling.
For numerically reflectionless input and data containing
both solitons and radiation, the remaining term accounts
for the continuous-spectrum contribution.
The pure-radiation benchmark uses $P_j=I$.
The benchmark-specific preconditioning and coordinate
scaling procedures are described in
Appendix~\ref{app:numerical-settings}.

For nonsingular $M_j$ and $g_j\ne0$, the QSVT inverse
routine~\cite{Gilyen2019} uses a block encoding of the
normalized matrix $M_j/\alpha_j$, where
$\alpha_j\geq\lVert M_j\rVert_2$, and a quantum state
representing $g_j/\lVert g_j\rVert_2$.
Let $p_j$ denote the effective inverse polynomial,
which approximates the scaled reciprocal function
\[
 p_j(\sigma)\simeq\frac{\eta_j}{\sigma},
 \qquad \sigma\in[\delta_j,x_{max,j}],
\]
where $x_{max,j}<1$ is  the upper endpoint of the fitted interval and $\delta_j>0$
is a lower bound on the smallest singular value of
$M_j/\alpha_j$.
For the singular value decomposition
$M_j=L_j\Sigma_jV_j^\dagger$, the desired inverse
transformation is
\[
 V_jp_j(\Sigma_j/\alpha_j)L_j^\dagger
 \simeq\alpha_j\eta_jM_j^{-1}.
\]
The normalized singular values need to lie within the
approximation interval of the configured inverse polynomial.
The polynomial degrees and circuit sizes used in the
numerical benchmarks are given in
Appendix~\ref{app:numerical-settings}.

In the fixed circuit phase convention, the
unnormalized success-branch amplitudes $z_j$ extracted
from the ideal statevector satisfy
\begin{equation}
 z_j\simeq
 \frac{\widetilde\gamma_j}{\lVert g_j\rVert_2}\,
 M_j^{-1}g_j,
 \label{eq:qsvt-output}
\end{equation}
where $\widetilde\gamma_j>0$ is the effective inverse
scale for $M_j$.
In the normalization above,
$\widetilde\gamma_j=\alpha_j\eta_j$, with any fixed
amplitude factors of the extracted inverse block
incorporated into $\eta_j$.
Restoring the scale and the physical collocation
coordinates gives
\begin{equation}
 \begin{gathered}
 \widehat y_j=
 \frac{\lVert g_j\rVert_2}{\widetilde\gamma_j}\,z_j,\qquad
 \widehat B_j=\mathcal U_j(\widehat y_j),\\
 \widehat q(x_j,t)=2\widehat B_2(x_j,0;t),\qquad
 \widehat r(x_j,t)=-\widehat q(x_j,t)^* .
 \end{gathered}
 \label{eq:field-recovery}
\end{equation}
This recovers the physical amplitudes without fitting the reconstructed field to a reference solution.

If $h_j=0$, we set $\widehat B_j=0$ and skip the
inverse solve.
In all cases, $\widehat B_2(x_j,0;t)$ is read directly
when $u=0$ is a system node.
Otherwise, evaluating Eq.~\eqref{eq:glm-second}
at $u=0$ with the same quadrature gives
\[
 \widehat B_2(x_j,0;t)
 =-F_{\mathrm{num}}(2x_j,t)^*
  -\sum_{p=0}^{n-1}d_p F_{\mathrm{num}}(2x_j+u_p,t)^*
                       (\widehat B_{1,j})_p .
\]
The same origin-evaluation rule is used for the QSVT-based
reconstruction and the classical LU-based reference
considered in Sec.~\ref{sec:verification}.

As in Sec.~\ref{sec:reflection-readout}, the present
implementation extracts the complex amplitudes directly
from the ideal statevector.
On quantum hardware, physical-field recovery would require
additional estimation of the success-branch normalization
and the relevant complex amplitudes with an appropriate
phase reference.
The QSVT circuit resource counts therefore do not
represent the total reconstruction cost, which also
includes classical GLM assembly, preconditioning,
block-encoding construction, and readout.

\FloatBarrier
\subsection{Hybrid reconstruction workflow}
\label{sec:e2e_protocol}

\begin{algorithm}[!htbp]
\caption{HQ-IST reconstruction for compatible AKNS flows}
\label{alg:e2e}
\small
\begin{algorithmic}[1]
\Require Initial field $q_0(x)$, dispersion $\Omega(k)$,
 scattering and output grids, requested times $\mathcal T$,
 spatial and GLM discretization settings,
 preconditioning and QSVT settings.
\Ensure On successful completion, the reconstructed field
 values $\widehat q(x_j,t)$ at all requested positions
 and times.

\State \textbf{[C]} Sample $q_0$ at spatial midpoints and compute
 $\{\widehat k_\nu,\widehat C_\nu(0)\}_{\nu=1}^{N_b}$
 as in Sec.~\ref{sec:scattering}, allowing $N_b=0$.

\For{each $t\in\mathcal T$}
 \State \textbf{[Q]} Prepare the boundary-corrected initial
 scattering state using midpoint Strang propagation,
 and apply $U_{\mathrm{evo}}(t)$ as in
 Secs.~\ref{sec:reflection-readout} and~\ref{sec:time}.

 \State \textbf{[SV]} Recover the continuous reflection data
 $\widehat R_l(t)$ from the time-dependent scattering state
 using Eq.~\eqref{eq:reflection-readout}.

 \State \textbf{[C]} Keep $\widehat k_\nu$ fixed and update
 $\widehat C_\nu(t)=\widehat C_\nu(0)
 e^{-2\mathrm{i}\Omega(\widehat k_\nu)t}$.

 \State \textbf{[C]} Assemble the Marchenko kernel
 $F_{\mathrm{num}}$ using Eq.~\eqref{eq:glm-kernel-2}.

 \For{each output position $x_j$}
  \State \textbf{[C]} Assemble the local GLM system
  $A_jB_j=h_j$ and form the solver system $M_jy_j=g_j$
  using the selected preconditioning and coordinate
  transformations.

  \If{$h_j=0$}
   \State \textbf{[C]} Set $\widehat B_j=0$.
  \Else
   \State \textbf{[C]} Configure the block encoding and
   QSVT inverse polynomial for $M_j$.
   If the normalized singular values fall outside the fitted interval, raise an
   exception and terminate the current run.

   \State \textbf{[Q]} Prepare the normalized right-hand side
   $g_j/\lVert g_j\rVert_2$ and apply the QSVT inverse circuit.

   \State \textbf{[SV]} Extract the unnormalized success-branch amplitudes $z_j$.

   \State \textbf{[C]} Restore the scale of $\widehat y_j$ and recover the physical collocation variables $\widehat B_j$ using Eq.~\eqref{eq:field-recovery}.
  \EndIf
  \State \textbf{[C]} Evaluate $\widehat q(x_j,t)$ from
  the recovered physical solution using the
  origin-evaluation rule of Sec.~\ref{sec:glm}.
 \EndFor
\EndFor
\end{algorithmic}
\end{algorithm}

Algorithm~\ref{alg:e2e} summarizes the complete HQ-IST
workflow from the prescribed initial field to physical
field samples at selected positions and times.
The common direct-scattering and inverse reconstruction
formulations are combined with the flow-dependent
spectral evolution without advancing through intermediate
physical-time steps.
The algorithm uses midpoint Strang propagation and quantum
continuous-spectrum phase updates as the default configuration.
The labels C, Q, and SV denote classical computation,
quantum-circuit operations simulated in the present
implementation, and direct extraction of ideal statevector
amplitudes, respectively.
Lie--Trotter propagation and cached classical phase updates
remain optional alternatives, as described in
Secs.~\ref{sec:spatial-circuit} and~\ref{sec:time}.
Section~\ref{sec:verification} evaluates the accuracy of
direct scattering and physical-field reconstruction for
the representative AKNS flows.

\FloatBarrier

\section{Numerical results and analysis}
\label{sec:verification}

We evaluate Algorithm~\ref{alg:e2e} to examine the accuracy
of the direct-scattering circuit and the reconstruction of
soliton and radiation dynamics within the common HQ-IST
framework.
The calculations use ideal statevector simulation, with
midpoint Strang propagation and quantum continuous-spectrum
phase updates as the default configuration.
Four reflectionless NLS and real mKdV benchmarks are used
to compare the direct-scattering accuracy of midpoint
Strang and Lie--Trotter propagation and to assess
physical-field reconstruction against exact soliton solutions.
Three real mKdV benchmarks with nonzero reflection are
then considered to assess continuous-spectrum time evolution
through the reconstructed radiation field.
For these benchmarks, we use an independent numerical PDE
solution as a physical-field reference and classical LU
as an additional inverse-stage reference.

\subsection{Benchmark setup and error measures}
\label{sec:benchmark-setup}

\noindent\textbf{Reflectionless benchmarks.}
We consider single- and two-soliton solutions of the
focusing NLS and real mKdV equations.
The initial fields and exact reference solutions are
constructed from the discrete scattering data in
Table~\ref{tab:soliton-benchmarks}.
With the norming convention of Sec.~\ref{sec:scattering}
and the spectral dispersion in Table~\ref{tab:flows}, define
\begin{equation}
\begin{aligned}
 G_{\mu\nu}&=\frac{\mathrm{i}}{k_\mu-k_\nu^*},&
 \zeta_\nu&=C_\nu(0)e^{2\mathrm{i}k_\nu x-2\mathrm{i}\Omega(k_\nu)t},\\
 \boldsymbol\zeta&=(\zeta_1,\ldots,\zeta_{N_b})^T,&
 \mathsf Z&=\operatorname{diag}(\zeta_1,\ldots,\zeta_{N_b}).
\end{aligned}
\label{eq:benchmark-finite-rank-data}
\end{equation}
The corresponding reflectionless field and initial profile are
\begin{equation}
 q_{\mathrm{ex}}^{(N_b)}(x,t)=
 -2\boldsymbol1^T[I_{N_b}+\mathsf Z^*G^T\mathsf ZG]^{-1}
 \boldsymbol\zeta^*,
 \qquad q_0(x)=q_{\mathrm{ex}}^{(N_b)}(x,0).
 \label{eq:benchmark-finite-rank-field}
\end{equation}
Here $N_b$ is the number of discrete eigenvalues,
$\boldsymbol1=(1,\ldots,1)^T$, $*$ denotes entrywise
complex conjugation, and the superscript $T$ denotes
transpose.
We use $q_{\mathrm{ex}}$ to denote the exact reference
field of the corresponding benchmark.
The discrete scattering data in
Table~\ref{tab:soliton-benchmarks} are used to construct
the initial and reference fields, but are not supplied
directly to the HQ-IST algorithm.
Instead, the algorithm computes the continuous and
discrete scattering data from the prescribed initial
field $q_0$.

\begin{table}[!htbp]
\centering\small
\caption{Parameters and comparison windows for the four
reflectionless benchmarks.
Entries in each two-soliton row are paired from top to bottom.}
\label{tab:soliton-benchmarks}
\label{tab:benchmark-soliton-data}
\label{tab:output-grids}
\setlength{\tabcolsep}{6pt}
\renewcommand{\arraystretch}{1.22}
\begin{tabular}{@{}lcllcc@{}}
\toprule
Case & $N_b$ & $k_\nu$ & $C_\nu(0)$
     & Output interval & $T$\\
\midrule
NLS single & 1
 & $0.7\mathrm{i}$
 & $-1.4e^{0.42-0.7\mathrm{i}}$
 & $[-6,6]$ & 1.2\\
NLS double & 2
 & $\begin{gathered}
      0.35+0.80\mathrm{i}\\
      -0.30+0.60\mathrm{i}
    \end{gathered}$
 & $\begin{gathered}
      -1.6\mathrm{i}e^{-2.4}\\
      -1.2\mathrm{i}e^{1.8}
    \end{gathered}$
 & $[-8,8]$ & 2.4\\
Real mKdV single & 1
 & $0.7\mathrm{i}$
 & $-1.4e^{0.42}$
 & $[-5,10]$ & 1.2\\
Real mKdV double & 2
 & $\begin{gathered}
      0.9\mathrm{i}\\
      0.5\mathrm{i}
    \end{gathered}$
 & $\begin{gathered}
      -1.8e^{-5.4}\\
      -e
    \end{gathered}$
 & $[-8,15]$ & 3.6\\
\bottomrule
\end{tabular}
\par\smallskip
\begin{minipage}{\linewidth}\footnotesize
All four cases use $N_x=121$ equally spaced output nodes.
The final comparison time is denoted by $T$.
\end{minipage}
\end{table}

\medskip\noindent\textbf{Nonzero-reflection benchmarks.}
To examine the continuous-spectrum contribution to
physical-field evolution, we consider three real mKdV
benchmarks with initial fields of the form
$q_0(x)=A\operatorname{sech}x$.
The Satsuma--Yajima scattering data give the upper-half-plane
eigenvalues $k_\nu=\mathrm{i}(A-\nu+\tfrac12)$ for positive
integers $\nu<A+\tfrac12$~\cite{SatsumaYajima1974}.
All three selected amplitudes have nonzero reflection.
Thus, $A=0.25$ gives pure radiation, $A=1.2$ gives one
soliton with radiation ($k_1=0.7\mathrm{i}$), and
$A=1.75$ gives two solitons with radiation
($k_1=1.25\mathrm{i}$, $k_2=0.25\mathrm{i}$).
These benchmarks allow us to examine the continuous-spectrum
contribution both in isolation and in the presence of
discrete scattering data.

In the same amplitude order, the output intervals and
numbers of samples are $([-24,24],81)$, $([-96,42],302)$,
and $([-96,112],467)$.
The mixed-case output grids are denser near the soliton
peaks.
Errors are reported at $t=0$ and at the respective final
times $T=2,16,16$.

Consistent with the reconstruction procedure in
Sec.~\ref{sec:glm}, the pure-radiation case ($A=0.25$)
uses $P_j=I$.
The one- and two-soliton cases with radiation ($A=1.2$
and $1.75$) use the discrete-spectrum-based left
preconditioner followed by diagonal balancing of the
pole unknowns.

The independent numerical reference $q_{\mathrm{num}}$
is obtained by evolving the same initial field using
Fourier pseudospectral spatial discretization and
fourth-order exponential time differencing (ETDRK4).
The PDE reference and HQ-IST fields are compared at
the same output positions and times.
The resulting discrepancies measure agreement with
the selected numerical reference rather than certified
errors relative to the exact continuum solution.

Appendix~\ref{app:numerical-settings} specifies the
scattering grids, GLM quadrature rules, preconditioning
and QSVT settings, and PDE-reference discretizations
for each benchmark.

\medskip\noindent\textbf{Error measures.}
Let $q_{\mathrm{HQ}}$ denote the physical field
reconstructed using QSVT.
For the three nonzero-reflection benchmarks,
$q_{\mathrm{LU}}$ denotes the field obtained by
classical LU factorization of the same local solver
system $M_jy_j=g_j$ used for QSVT.
Both reconstructions use identical computed scattering
data, GLM discretization, and benchmark-specific
preconditioning and coordinate scaling.
For either solver, the physical collocation coordinates
are recovered through $\mathcal U_j$, and the field is
evaluated as $q(x_j,t)=2B_2(x_j,0;t)$ using the
origin-evaluation rule in Sec.~\ref{sec:glm}.
This comparison isolates the discrepancy between the
two inverse solvers for the same numerical input.

For two sampled fields $f$ and $g$, with $g$ denoting
the reference field, define the weighted norm
$\|f\|_\omega^2=\sum_j\omega_j|f_j|^2$, where
$\omega_j$ are the composite trapezoidal weights on the
output grid.
We use the relative $L^2$ error, maximum absolute error,
and relative squared-norm discrepancy, respectively,
given by
\begin{equation}
 E_2(f,g)=\frac{\|f-g\|_\omega}{\|g\|_\omega},~~
 E_\infty(f,g)=\max_j|f_j-g_j|,~~
 E_M(f,g)=\frac{\bigl|\|f\|_\omega^2-\|g\|_\omega^2\bigr|}
                  {\|g\|_\omega^2}.
\label{eq:field-error-metrics}
\end{equation}
In Table~\ref{tab:initial-final-errors}, we take
$(f,g)=(q_{\mathrm{HQ}},q_{\mathrm{ex}})$, using the full
complex reconstruction.
In Table~\ref{tab:mkdv-radiation-errors}, we take
$(f,g)=(\operatorname{Re}q_{\mathrm{HQ}},q_{\mathrm{num}})$
to compare the reconstructed real mKdV profiles with
the PDE reference.
The quantity $E_M$ compares the squared field norms
over the prescribed output interval at a fixed time.
It does not measure temporal conservation of the norm.
All field comparisons are performed without phase,
translation, or amplitude fitting.

For the nonzero-reflection benchmarks, the radiation
field may have a much smaller amplitude than the soliton
peaks.
A full-profile error can therefore be insufficient to
characterize the accuracy of the radiation reconstruction.
We additionally measure the relative error over a
selected radiation window $I_{\mathrm{tail}}$ and the
discrepancy between the QSVT-based and LU-based
reconstructions,
\begin{subequations}\label{eq:nonzero-reflection-errors}
\begin{align}
 E_{2,\mathrm{tail}}(t)
 &=\frac{\|\operatorname{Re}q_{\mathrm{HQ}}-q_{\mathrm{num}}
            \|_{\omega,I_{\mathrm{tail}}}}
         {\|q_{\mathrm{num}}\|_{\omega,I_{\mathrm{tail}}}},
 \label{eq:mkdv-radiation-tail-error}\\
 E_{\mathrm{QSVT}|\mathrm{LU}}(t)
 &=\frac{\|\operatorname{Re}(q_{\mathrm{HQ}}-q_{\mathrm{LU}})\|_\omega}
         {\|\operatorname{Re}q_{\mathrm{LU}}\|_\omega}.
 \label{eq:qsvt-lu-discrepancy}
\end{align}
\end{subequations}
Here $\|\cdot\|_{\omega,I_{\mathrm{tail}}}$ denotes the
weighted norm restricted to the output nodes within
$I_{\mathrm{tail}}$.
At $t=T$, we report $E_{2,\mathrm{tail}}$ on
$I_{\mathrm{tail}}=[-24,-4.2]$ for pure radiation and
$I_{\mathrm{tail}}=[-72,-8]$ for both mixed cases.
We report $E_{\mathrm{QSVT}|\mathrm{LU}}$ on the full
output grid at $t=0$ and $t=T$.
The full-profile errors in
Tables~\ref{tab:initial-final-errors}
and~\ref{tab:mkdv-radiation-errors} use all prescribed
output nodes at each reported time.

To assess the spatial-discretization accuracy of the
direct-scattering circuits independently of the inverse
reconstruction, we vary
$N_s\in\{128,256,512,1024,2048\}$ for the reflectionless
benchmarks while fixing the scattering intervals and
spectral grids.
Midpoint Strang and Lie--Trotter propagation use identical
midpoint potential samples at each resolution.
For each scattering interval $[-L,L]$, the spatial step
is $h_x=2L/N_s$, as defined in Sec.~\ref{sec:spatial-circuit}.
The direct-scattering errors are defined as
\begin{equation}
 E_a(h_x)=\max_l
 |a_{h_x}(k_l)-a_{\mathrm{ex}}(k_l)|,~~
 E_R(h_x)=\max_l|R_{h_x}(k_l)|,~~
 a_{\mathrm{ex}}(k)=
 \prod_{\nu=1}^{N_b}\frac{k-k_\nu}{k-k_\nu^*}.
 \label{eq:scattering-errors}
\end{equation}
Here $a_{h_x}$ and $R_{h_x}$ are recovered from the quantum
circuits, while $a_{\mathrm{ex}}$ is determined by
the exact discrete eigenvalues in
Table~\ref{tab:soliton-benchmarks}.
Since the exact reflection coefficient vanishes,
$E_R(h_x)$ measures the maximum spurious reflection
generated by the numerical direct-scattering procedure.

\FloatBarrier
\subsection{Reconstruction with reflectionless data}
\label{sec:reflectionless-reconstruction}

\begin{figure}[!htbp]
\centering
\includegraphics[width=0.74\linewidth]{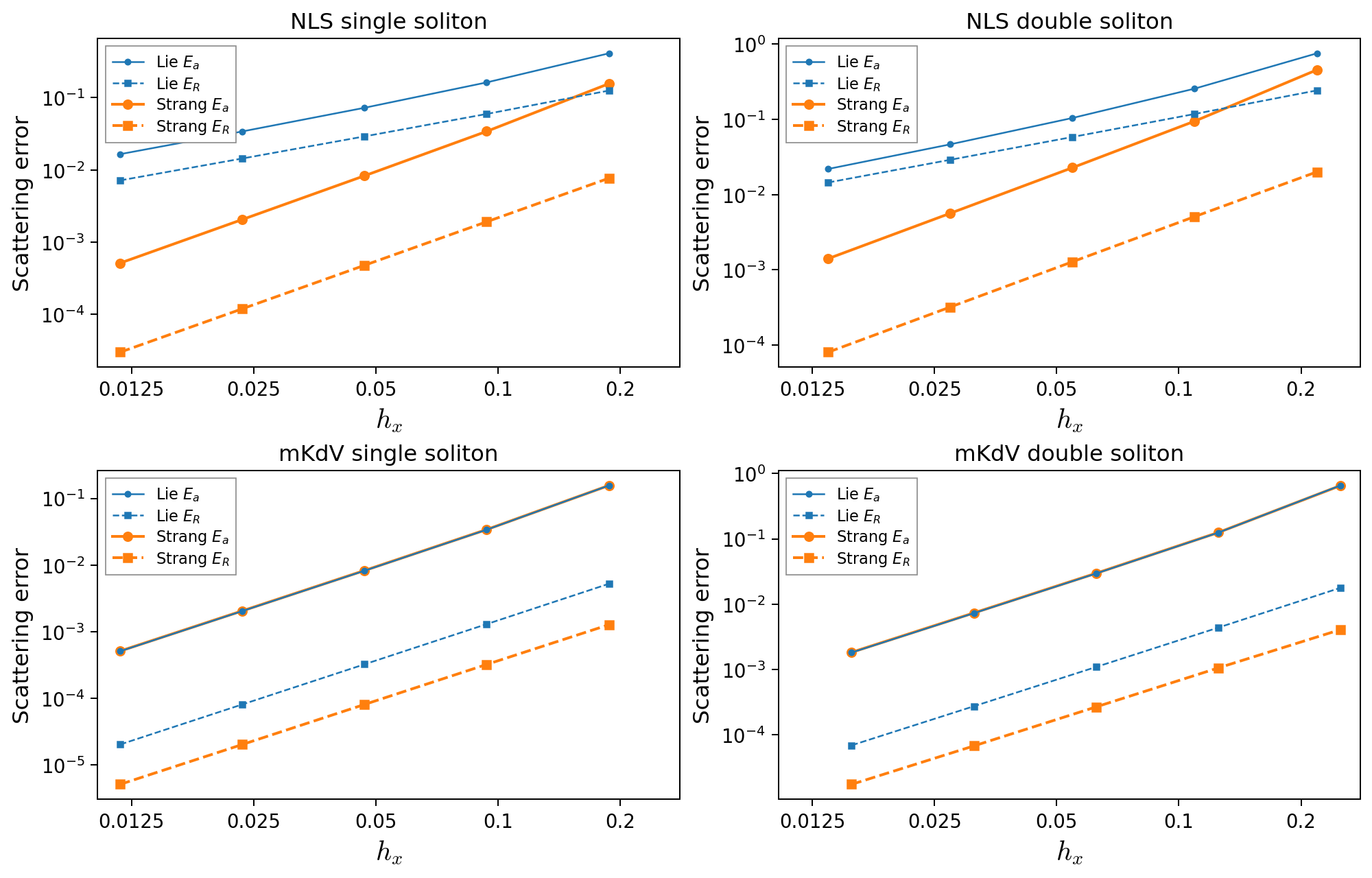}
\caption{Direct-scattering errors versus spatial step $h_x$ on
logarithmic scales. Blue curves denote Lie--Trotter propagation
and orange curves denote midpoint Strang propagation.
Circles indicate $E_a$ and squares indicate $E_R$.
Panels show NLS single, NLS double, real mKdV single, and
real mKdV double in reading order.
From left to right, the points on each curve correspond to
$N_s=2048,1024,512,256,128$.}
\label{fig:scattering-convergence}
\end{figure}

\noindent\textbf{Direct-scattering convergence.}
Figure~\ref{fig:scattering-convergence} compares the
direct-scattering errors of midpoint Strang and
Lie--Trotter propagation using
Eq.~\eqref{eq:scattering-errors}.
For the NLS benchmarks, the measured errors exhibit
approximately first-order convergence for Lie--Trotter
and second-order convergence for midpoint Strang,
consistent with the spatial propagator accuracy
established in Sec.~\ref{sec:spatial-circuit}.
The reduction in the reflection-coefficient error
is also consistent with the error bound in
Eq.~\eqref{eq:reflection-error}.

For the NLS single soliton at $N_s=1024$, midpoint
Strang gives $E_a=2.06040\times10^{-3}$ and
$E_R=1.19871\times10^{-4}$, compared with
$3.40838\times10^{-2}$ and $1.43915\times10^{-2}$,
respectively, for Lie--Trotter.
The maximum spurious reflection is therefore reduced
by approximately a factor of $120$.
As shown in Sec.~\ref{sec:spatial-circuit}, this
improvement is achieved without increasing the number
of controlled spectral rotations per spatial slice
or introducing additional propagation ancillas.
Circuit resources and simulation timings for this
comparison are reported in Appendix~\ref{app:resources},
Table~\ref{tab:direct-scattering-resources}.

For the real mKdV benchmarks, both splittings exhibit
approximately second-order decay in the measured scattering
errors over the tested refinements.
The two splittings also give nearly identical errors in
the scattering coefficient $a(k)$.
The observed second-order convergence of the Lie--Trotter
scattering observables can be explained by the structure
of the spatial step for real-valued potentials.
Since the $R_x$ rotations are identities in this case,
define
\[
 Z_{h_x}(k)=R_z(2kh_x),\qquad
 Y_i=R_y(\theta_{y,i}).
\]
The Lie--Trotter step in
Eq.~\eqref{eq:spatial-lie} can then be expressed as
\[
 U_i^{(1)}(k)=Z_{h_x}(k)Y_i
 =Z_{h_x}(k)^{1/2}\widetilde U_i^{(2)}(k)
                 Z_{h_x}(k)^{-1/2},
\]
where
\[
 \widetilde U_i^{(2)}(k)
 =Z_{h_x}(k)^{1/2}Y_iZ_{h_x}(k)^{1/2}
\]
is an alternative symmetric second-order step.
Since $Z_{h_x}(k)$ is independent of the spatial index $i$,
the same similarity relation holds for the ordered
spatial products.
The diagonal Jost boundary-phase corrections commute
with $Z_{h_x}(k)^{1/2}$, so the corresponding scattering
coefficients satisfy
\[
 a_{h_x}^{(1)}(k)=\widetilde a_{h_x}^{(2)}(k),\qquad
 b_{h_x}^{(1)}(k)=e^{\mathrm{i}kh_x}
                 \widetilde b_{h_x}^{(2)}(k),
\]
where $\widetilde a_{h_x}^{(2)}$ and
$\widetilde b_{h_x}^{(2)}$ are obtained using the alternative
symmetric step.

Consequently, the scattering coefficient $a(k)$ retains
the second-order spatial-discretization accuracy of the
alternative symmetric step.
For reflectionless data, the additional phase factor
in $b_{h_x}^{(1)}$ does not affect the magnitude of the
spurious reflection.
These properties explain why the measured scattering
errors can exhibit second-order convergence even
though the Lie--Trotter propagator is generally only
first-order accurate.
The separate finite-boundary truncation error remains
present, as discussed in Sec.~\ref{sec:spatial-circuit}.

\begin{figure}[!htbp]
\centering
\includegraphics[width=0.9\linewidth]{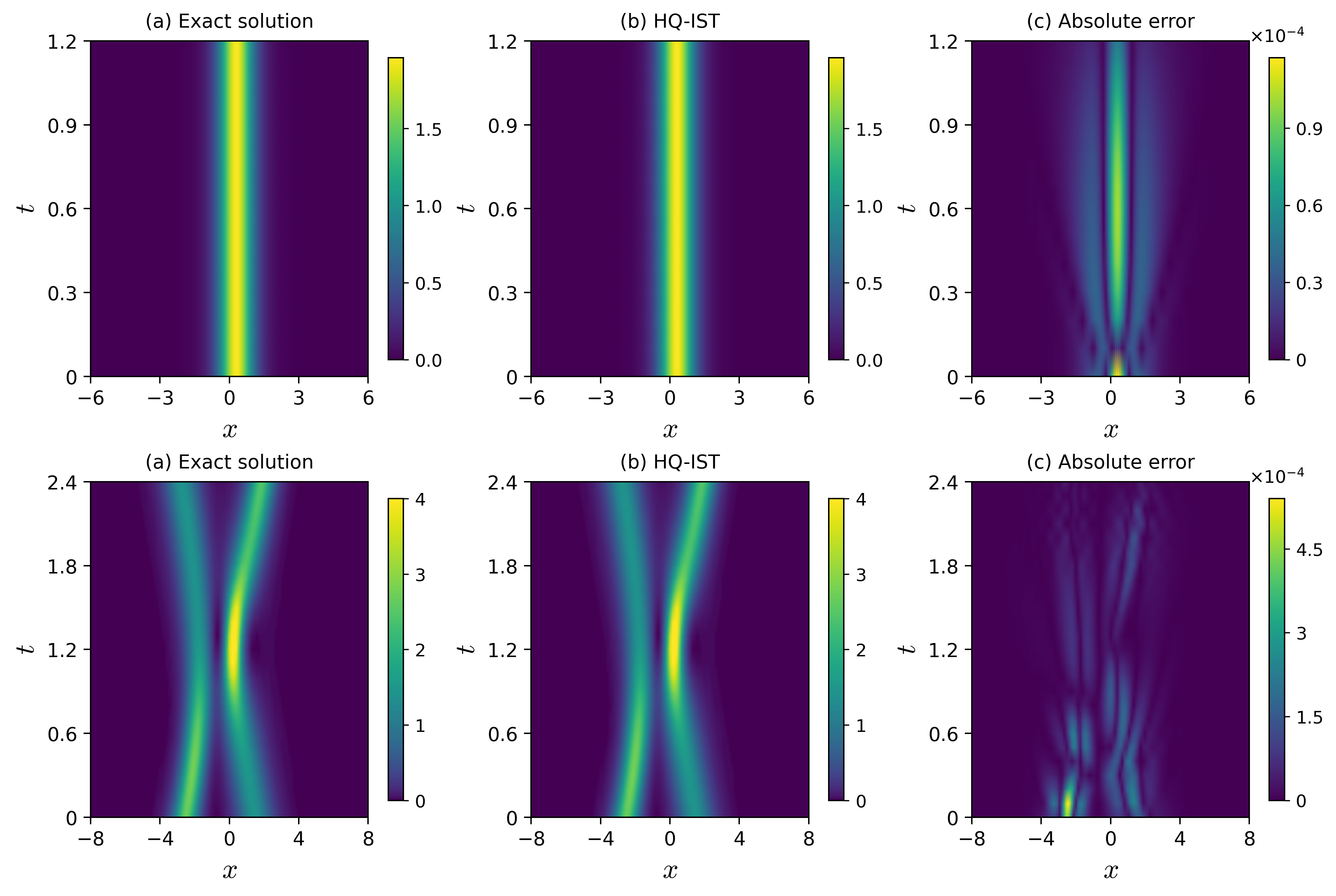}
\caption{NLS intensity reconstruction for the single-soliton
(top) and two-soliton (bottom) cases.
Columns show $|q_{\mathrm{ex}}|^2$,
$|q_{\mathrm{HQ}}|^2$, and
$\big||q_{\mathrm{HQ}}|^2-|q_{\mathrm{ex}}|^2\big|$
as functions of $x$ and $t$.
Exact and reconstructed intensities share a color scale
within each row.
Error panels use separate scales.}
\label{fig:nls-spacetime}
\end{figure}

\begin{figure}[!htbp]
\centering
\includegraphics[width=0.9\linewidth]{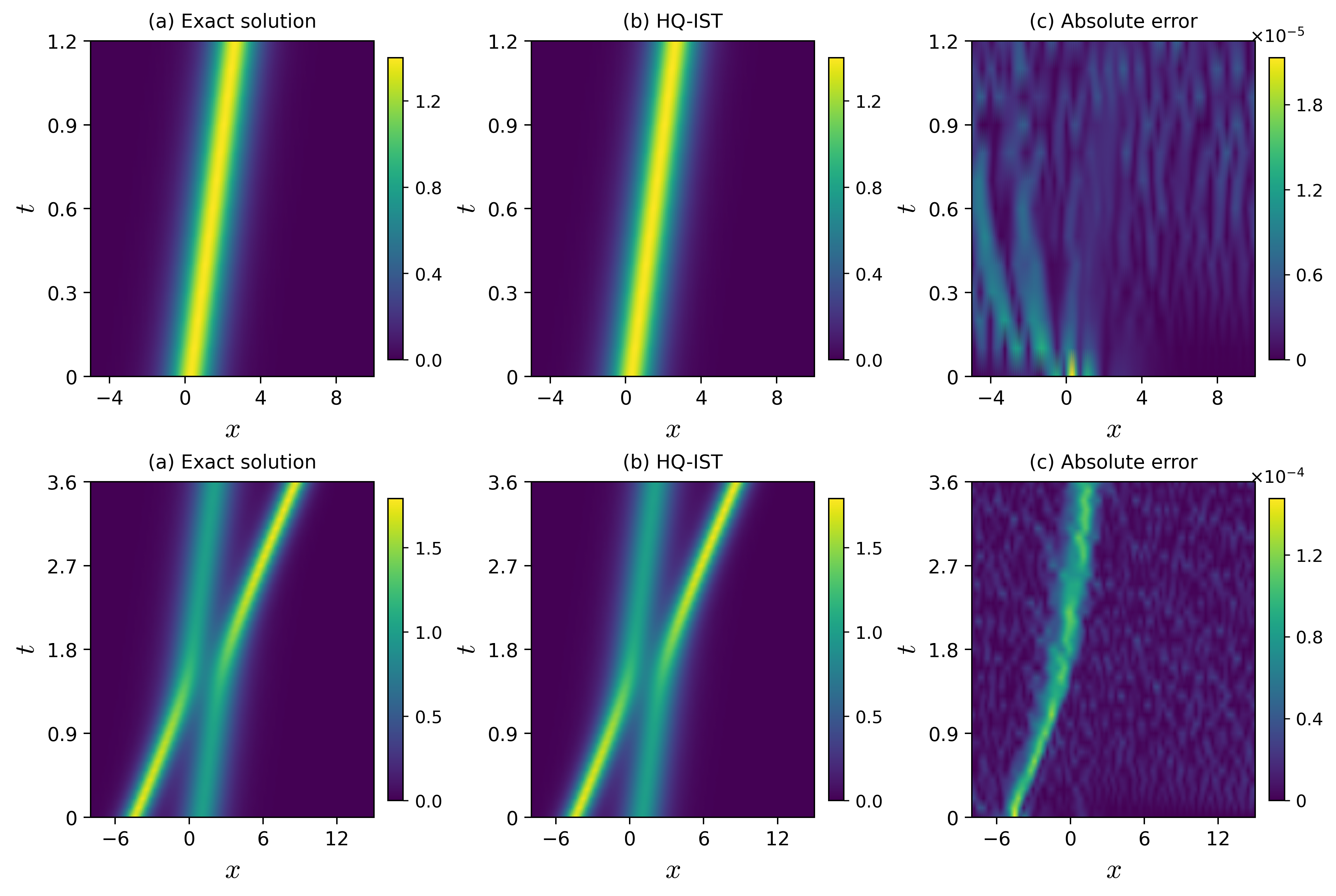}
\caption{Real mKdV field reconstruction for the single-soliton
(top) and two-soliton (bottom) cases.
Columns show $q_{\mathrm{ex}}$,
$\operatorname{Re}q_{\mathrm{HQ}}$, and
$|q_{\mathrm{HQ}}-q_{\mathrm{ex}}|$.
Exact and reconstructed fields share a color scale within
each row.
Error panels use separate scales.
The error includes the imaginary component of
$q_{\mathrm{HQ}}$.}
\label{fig:mkdv-spacetime}
\end{figure}

\medskip\noindent\textbf{Physical-field reconstruction.}
We next assess the physical-field reconstruction obtained
by combining the computed scattering data, their temporal
evolution, and the common GLM inverse formulation.
Figure~\ref{fig:nls-spacetime} compares the reconstructed
and exact NLS intensities, and
Fig.~\ref{fig:mkdv-spacetime} shows the corresponding
real mKdV fields.

The single-soliton benchmarks share the discrete eigenvalue
$k_1=0.7\mathrm{i}$ and the initial modulus
$|q_0(x)|=1.4\operatorname{sech}[1.4(x-0.3)]$.
Despite their common initial modulus, the two flows
exhibit different soliton dynamics.
The NLS intensity peak remains stationary, whereas the
real mKdV soliton center follows
$x_c(t)=0.3+1.96t$, consistent with their respective
spectral dispersions and the norming-coefficient
evolution in Eq.~\eqref{eq:spectral-time-disc}.
The two-soliton benchmarks further examine the
reconstruction of interacting or separating solitons.
Using the distinct discrete scattering data in
Table~\ref{tab:soliton-benchmarks}, HQ-IST reproduces
the NLS interaction and separation and the two real
mKdV soliton trajectories.

Table~\ref{tab:initial-final-errors} summarizes the
physical-field reconstruction errors at the initial
and final times.
The relative $L^2$ errors remain below $10^{-4}$ for
all four benchmarks at both reported times.
The largest error among the eight entries is
$9.72765\times10^{-5}$, attained by the NLS two-soliton
solution at $t=0$.
The same case also gives the largest final-time error,
$E_2=6.20906\times10^{-5}$ at $t=2.4$.
Although Fig.~\ref{fig:nls-spacetime} presents the NLS
intensities, the errors in
Table~\ref{tab:initial-final-errors} are evaluated using
the full complex fields and therefore also account for
phase discrepancies.

\begin{table}[!htbp]
  \captionsetup{justification=raggedright,singlelinecheck=false}
  \centering
  \caption{Initial and final reconstruction errors relative to the
  exact soliton fields for the four reflectionless benchmarks.}
  \label{tab:initial-final-errors}
  \small
  \setlength{\tabcolsep}{3pt}
  \renewcommand{\arraystretch}{1.12}
  \begin{tabular*}{\linewidth}{@{\extracolsep{\fill}}lcccc@{}}
    \toprule
    Case & \(t\) & \(E_2\) & \(E_\infty\) & \(E_M\) \\
    \midrule
    NLS single & \(0\)
      & \(6.47919\times 10^{-5}\) & \(7.23808\times 10^{-5}\)
      & \(9.70349\times 10^{-7}\) \\
    & \(1.2\)
      & \(5.20788\times 10^{-5}\) & \(3.08319\times 10^{-5}\)
      & \(9.68205\times 10^{-7}\) \\
    \addlinespace[2pt]
    NLS double & \(0\)
      & \(9.72765\times 10^{-5}\) & \(1.42539\times 10^{-4}\)
      & \(3.14202\times 10^{-6}\) \\
    & \(2.4\)
      & \(6.20906\times 10^{-5}\) & \(7.59448\times 10^{-5}\)
      & \(3.18705\times 10^{-6}\) \\
    \addlinespace[2pt]
    Real mKdV single & \(0\)
      & \(1.20223\times 10^{-5}\) & \(2.13059\times 10^{-5}\)
      & \(9.66225\times 10^{-7}\) \\
    & \(1.2\)
      & \(6.85977\times 10^{-6}\) & \(6.54111\times 10^{-6}\)
      & \(9.66081\times 10^{-7}\) \\
    \addlinespace[2pt]
    Real mKdV double & \(0\)
      & \(5.16363\times 10^{-5}\) & \(1.47589\times 10^{-4}\)
      & \(5.34989\times 10^{-5}\) \\
    & \(3.6\)
      & \(5.48365\times 10^{-5}\) & \(9.29601\times 10^{-5}\)
      & \(5.35021\times 10^{-5}\) \\
    \bottomrule
  \end{tabular*}
\end{table}

These results demonstrate that the common direct-scattering
and inverse reconstruction formulations can recover the
distinct soliton dynamics of the focusing NLS and real
mKdV equations through their respective spectral
dispersions.
For these reflectionless benchmarks, the discrete-spectrum
contribution is handled by classical computation and
preconditioning, while the inverse solver also accounts
for the numerical reflection retained in the GLM system.
The reported errors therefore assess the complete hybrid
reconstruction rather than the accuracy of QSVT in
isolation.
Inverse-circuit resources and simulation timings are
reported in Appendix~\ref{app:resources},
Table~\ref{tab:inverse-reconstruction-resources}.

\FloatBarrier
\subsection{Reconstruction with nonzero reflection}
\label{sec:mkdv-radiation}

As discussed in Sec.~\ref{sec:time}, the continuous-spectrum
phase circuit has no effect on exact reflectionless
scattering data.
The nonzero-reflection benchmarks considered here assess
the cubic spectral phase evolution through its contribution
to the reconstructed physical field.
For pure radiation, the Marchenko kernel contains only
the continuous-spectrum contribution.
For the two mixed cases, this contribution is combined
with the classically evolved discrete scattering data
in the same GLM formulation.

\begin{figure}[!htbp]
\centering
\includegraphics[width=\linewidth]{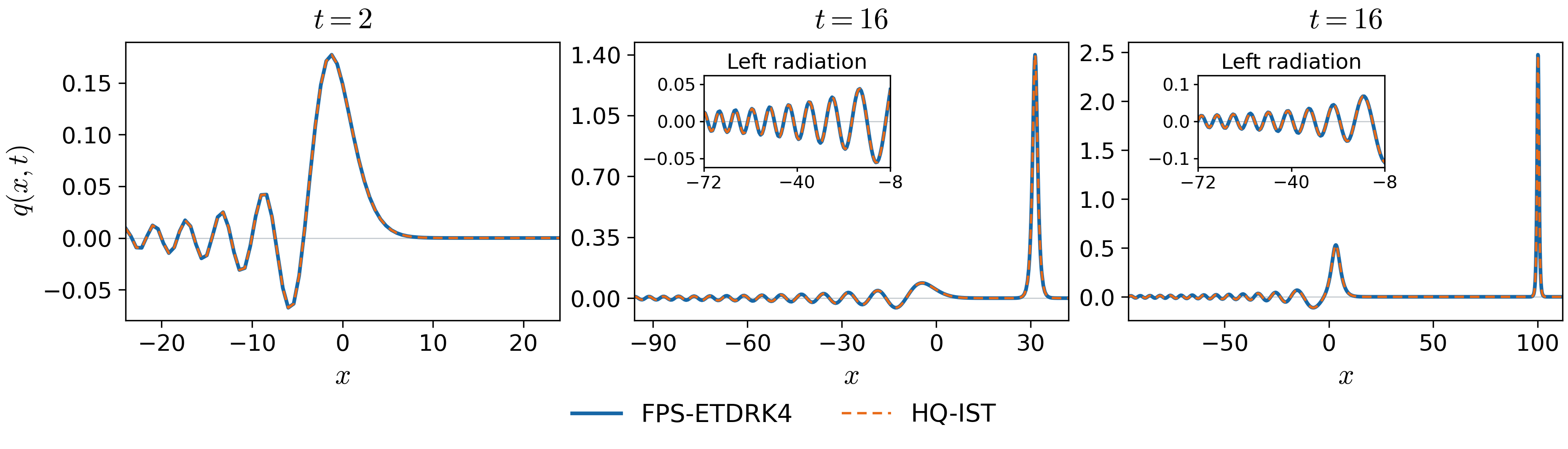}
\caption{Final-time profiles for real mKdV with
$q_0(x)=A\operatorname{sech}x$ and $A=0.25,1.2,1.75$
from left to right.
The blue solid line (FPS-ETDRK4) shows the Fourier
pseudospectral reference solution computed with ETDRK4
time stepping.
The orange dashed line (HQ-IST) shows
$\operatorname{Re}q_{\mathrm{HQ}}$.
The insets in the middle and right panels magnify
the radiation tails on $x\in[-72,-8]$.}
\label{fig:mkdv-radiation-final}
\end{figure}

Figure~\ref{fig:mkdv-radiation-final} compares the
HQ-IST reconstructions with the independent numerical
PDE solutions at the final time of each benchmark.
The pure-radiation profile exhibits an oscillatory tail
extending to the left.
For the two mixed cases, a similar radiative tail
coexists with one or two right-moving soliton peaks,
respectively.
The insets show the radiation profiles separately from
the larger soliton peaks.

The direction of radiation propagation is consistent
with the cubic spectral dispersion of the real mKdV flow.
From Eqs.~\eqref{eq:spectral-time-cont}
and~\eqref{eq:glm-kernel-1}, the continuous-spectrum
contribution to $F(2x,t)$ contains the oscillatory factor
$e^{\mathrm{i}(2kx+8k^3t)}$.
With the physical wavenumber $\xi=2k$, its phase takes
the form $\xi x-\omega(\xi)t$, where
$\omega(\xi)=-\xi^3$ is the dispersion relation of
the real mKdV equation linearized about $q=0$.
The corresponding group velocity is
$\omega'(\xi)=-3\xi^2$, which is negative for
$\xi\ne0$ and is consistent with the leftward
propagation of the radiation observed in
Fig.~\ref{fig:mkdv-radiation-final}.
The reconstruction thus recovers both the soliton
motion associated with the discrete scattering data
and the dispersive radiation associated with the
continuous scattering data.

\begin{table}[!htbp]
\centering\footnotesize
\caption{Initial and final reconstruction discrepancies
for the nonzero-reflection real mKdV benchmarks.
The QSVT-based reconstructions are compared with the
numerical PDE reference and the corresponding
LU-based reconstructions.}
\label{tab:mkdv-radiation-errors}
\setlength{\tabcolsep}{2.5pt}\renewcommand{\arraystretch}{1.22}
\begin{tabular}{@{}lrrccccc@{}}
\toprule
Case & $A$ & $t$ & $E_2$ & $E_\infty$ & $E_M$
& $E_{2,\mathrm{tail}}$ & $E_{\mathrm{QSVT}|\mathrm{LU}}$ \\
\midrule
Pure radiation & 0.25 & 0
& $3.20281\times10^{-5}$ & $5.82379\times10^{-6}$
& $7.55990\times10^{-6}$ & --- & $2.81067\times10^{-5}$ \\
& & 2
& $2.99029\times10^{-5}$ & $4.76103\times10^{-6}$
& $1.93528\times10^{-5}$ & $8.56036\times10^{-5}$
& $2.24966\times10^{-5}$ \\
\addlinespace
One soliton + rad. & 1.2 & 0
& $7.31512\times10^{-6}$ & $8.71065\times10^{-6}$
& $6.35316\times10^{-7}$ & --- & $7.85613\times10^{-6}$ \\
& & 16
& $2.54400\times10^{-5}$ & $8.80608\times10^{-6}$
& $1.36583\times10^{-6}$ & $2.37143\times10^{-4}$
& $2.53779\times10^{-5}$ \\
\addlinespace
Two solitons + rad. & 1.75 & 0
& $3.17670\times10^{-5}$ & $6.31951\times10^{-5}$
& $3.87277\times10^{-5}$ & --- & $3.19458\times10^{-5}$ \\
& & 16
& $2.32654\times10^{-4}$ & $6.60892\times10^{-5}$
& $2.38513\times10^{-5}$ & $1.75201\times10^{-4}$
& $2.32653\times10^{-4}$ \\
\bottomrule
\end{tabular}
\end{table}

Table~\ref{tab:mkdv-radiation-errors} quantifies the
agreement between the HQ-IST and numerical PDE
solutions.
The largest final-time full-profile discrepancy
occurs for two solitons with radiation
($E_2=2.33\times10^{-4}$), while the largest
relative discrepancy over the radiation window
occurs for one soliton with radiation
($E_{2,\mathrm{tail}}=2.37\times10^{-4}$).
For the latter case, the full-profile discrepancy is
$E_2=2.54\times10^{-5}$, approximately an order of
magnitude smaller than the radiation-window discrepancy.
This difference illustrates the importance of assessing
the weak radiation field separately, since its contribution
to the full-profile norm can be masked by the larger
soliton peak.
The radiation-window results provide additional evidence
that the cubic spectral phase circuit recovers the
continuous-spectrum dynamics within the complete
hybrid reconstruction.

To assess the inverse solver separately, we compare
the QSVT-based and LU-based reconstructions obtained
from identical local solver systems.
At the respective final times, the QSVT--LU discrepancies
defined in Eq.~\eqref{eq:qsvt-lu-discrepancy} are
$2.24966\times10^{-5}$ for pure radiation,
$2.53779\times10^{-5}$ for one soliton with radiation,
and $2.32653\times10^{-4}$ for two solitons with radiation.
In the two mixed cases, these discrepancies are comparable
in magnitude to the corresponding full-profile
discrepancies against the PDE reference.
This observation indicates that the accuracy of the
inverse solver is relevant to the overall reconstruction
accuracy.
However, the two error measures have different reference
fields and normalization factors, and the errors from
different computational stages may interact.
The individual contributions of scattering-data
approximation, GLM discretization, and QSVT inversion
to the full-profile discrepancy cannot therefore be
determined from these comparisons alone.

Taken together, the reflectionless and nonzero-reflection
benchmarks demonstrate that the common HQ-IST framework
can reconstruct soliton and radiation dynamics using
the spatial spectral problem and inverse scattering
formulation shared by the considered AKNS flows.
The nonzero-reflection real mKdV benchmarks specifically
assess the cubic continuous-spectrum phase evolution,
complementing the reflectionless benchmarks that primarily
assess soliton reconstruction and direct-scattering
accuracy.

\FloatBarrier

\section{Conclusions}\label{sec:conclusion}

We developed an HQ-IST framework for isospectral AKNS
flows under the compact reduction, exploiting the common
spatial spectral problem and GLM formulation while
incorporating flow-dependent spectral evolution.
The midpoint Strang circuit achieves second-order accuracy
in the spatial propagator while retaining the asymptotic
high-level rotation count of $O(N_s m)$ without introducing
additional propagation ancillas.
The general temporal phase circuit construction requires
$O(m^{d_\Omega})$ high-level phase gates for polynomial
spectral dispersions of fixed degree $d_\Omega$.

Ideal statevector simulations demonstrate the reconstruction
of soliton and radiation dynamics within the common framework.
For the NLS single-soliton benchmark at $N_s=1024$,
midpoint Strang reduces the maximum spurious reflection
by a factor of approximately $120$ relative to Lie--Trotter.
The four reflectionless benchmarks yield a maximum final-time
relative $L^2$ error of $6.21\times10^{-5}$.
The three real mKdV benchmarks with nonzero reflection
resolve left-going radiation, either alone or alongside
right-moving solitons, with maximum final-time relative
$L^2$ discrepancies of $2.33\times10^{-4}$ over the full
real-field profiles and $2.37\times10^{-4}$ over the radiation
windows against independent numerical PDE solutions.
The common formulation also provides a basis for extending
HQ-IST to higher-order and mixed AKNS flows.

\appendix
\section*{Appendix}
\section{Reduced isospectral AKNS flows and scattering-data evolution}
\label{app:flows}
For the spatial matrix $U$ in Eq.~\eqref{eq:akns}, write the temporal
problem for the $j$th homogeneous isospectral flow as
\begin{equation}
 \Phi_{t_j}=V_j\Phi,\qquad
 V_j=\begin{pmatrix} A_j&B_j\\ C_j&-A_j\end{pmatrix},\qquad j\geq1 .
 \label{eq:app-temporal-matrix}
\end{equation}
The zero-curvature condition~\eqref{eq:zero-curvature} gives
\begin{equation}
 \begin{aligned}
 (A_j)_x&=qC_j-rB_j,\\
 q_{t_j}&=(B_j)_x+2\ii kB_j+2qA_j,\\
 r_{t_j}&=(C_j)_x-2\ii kC_j-2rA_j .
 \end{aligned}
 \label{eq:app-zero-curvature-components}
\end{equation}
Matching powers of $k$ and imposing $r=-q^*$ gives the reduced AKNS
recursion~\cite[Sec.~3.3]{Chen2006}. With $f_j=q_{t_j}$ and the time
normalization of the two flows below, it reads
\[
 f_1=q_x,\qquad
 f_{j+1}=-\ii\left[(f_j)_x+
 2q\int_{-\infty}^{x}(q^*f_j+qf_j^*)(y)\,dy\right].
\]
The integral is real, so the companion flow satisfies $r_{t_j}=-f_j^*$
at every order. Under the  reduction $r=-q^*$, these flows form the focusing
NLS hierarchy. Its odd-order flows form the complex mKdV subhierarchy,
with translation at $j=1$ and the complex mKdV equation at $j=3$.

For $j=2$ the entries of $V_2$ are
\begin{equation}
 A_2=2\ii k^2+\ii qr,\qquad
 B_2=-2kq-\ii q_x,\qquad C_2=-2kr+\ii r_x .
 \label{eq:app-V2}
\end{equation}
Substitution in Eq.~\eqref{eq:app-zero-curvature-components} gives
\begin{equation}
 q_{t_2}=-\ii q_{xx}+2\ii q^2r,\qquad
 r_{t_2}=\ii r_{xx}-2\ii qr^2 .
 \label{eq:app-second-flow}
\end{equation}
For $j=3$ the entries of $V_3$ are
\begin{equation}
 \begin{aligned}
 A_3&=-4\ii k^3-2\ii kqr+rq_x-qr_x,\\
 B_3&=4k^2q+2\ii kq_x-q_{xx}+2q^2r,\\
 C_3&=4k^2r-2\ii kr_x-r_{xx}+2qr^2 .
 \end{aligned}
 \label{eq:app-V3}
\end{equation}
The same substitution gives
\begin{equation}
 q_{t_3}=-q_{xxx}+6qrq_x,\qquad
 r_{t_3}=-r_{xxx}+6qrr_x .
 \label{eq:app-third-flow}
\end{equation}
Under $r=-q^*$, Eqs.~\eqref{eq:app-second-flow} and~\eqref{eq:app-third-flow}
give the focusing NLS and complex mKdV flows in
Eqs.~\eqref{eq:nls} and~\eqref{eq:cmkdv}, respectively. The third flow
preserves real $q$, giving the real mKdV equation used in the benchmarks.

At either spatial infinity the fields vanish. In the normalization above
the homogeneous time matrix tends to
$V_{j,\infty}=-\tfrac12\ii^{j-1}(2\ii k)^j\sigma_3
=\ii\Omega_j(k)\sigma_3$~\cite[Sec.~3.3.1]{Chen2006}. Hence
\begin{equation}
 \begin{aligned}
 \Omega_j(k)&=(-1)^j2^{j-1}k^j,\qquad
 \Omega_2(k)=2k^2,\qquad \Omega_3(k)=-4k^3,\\
 \Omega_{\alpha,\beta}(k)&=\alpha\Omega_2(k)+\beta\Omega_3(k)
                           =2\alpha k^2-4\beta k^3 .
 \end{aligned}
 \label{eq:app-temporal-dispersions}
\end{equation}
The last line corresponds to $V=\alpha V_2+\beta V_3$ in
Eq.~\eqref{eq:mixed} and Table~\ref{tab:flows}.

Write $t$ for the time of the selected flow and $\Omega$ for its
dispersion. The Jost normalization~\eqref{eq:jost-boundary} gives
\begin{equation}
 \begin{aligned}
 (\partial_t-V)\psi&=-\ii\Omega(k)\psi,&
 (\partial_t-V)\bphi&=-\ii\Omega(k)\bphi,\\
 (\partial_t-V)\phi&=+\ii\Omega(k)\phi,&
 (\partial_t-V)\bpsi&=+\ii\Omega(k)\bpsi .
 \end{aligned}
 \label{eq:app-jost-time-gauge}
\end{equation}
Differentiating the scattering relations~\eqref{eq:scattering-relations}
therefore yields
\begin{equation}
 a_t=\ba_t=0,\qquad b_t=-2\ii\Omega(k)b,\qquad
 \bb_t=+2\ii\Omega(k)\bb .
 \label{eq:app-scattering-time-derivative}
\end{equation}
Since $a$ is time independent in the upper half-plane, its simple zeros
$k_\nu$ and $a'(k_\nu)$ are fixed. Differentiating
$\psi(x,k_\nu,t)=b_\nu(t)\phi(x,k_\nu,t)$ and using
$C_\nu=-\ii b_\nu/a'(k_\nu)$ gives
\begin{equation}
 \partial_t b_\nu=-2\ii\Omega(k_\nu)b_\nu,\qquad
 \partial_t C_\nu=-2\ii\Omega(k_\nu)C_\nu .
 \label{eq:app-discrete-time-derivative}
\end{equation}
Together with $R=b/a$, these identities give Eq.~\eqref{eq:spectral-time}.
For higher flows the corresponding $\Omega_j$ determines the real-axis
phase and the discrete norming update. At fixed admissible initial data
and fixed grids, the direct-scattering circuit and the form of the GLM
equations are common to these flows.

\section{Wronskian derivation of the discrete norming coefficient}
\label{app:norming}

Fix the time and use the Jost normalization and bilinear
Wronskian defined in Sec.~\ref{sec:scattering}.
Since $U_k=-\ii\sigma_3$, differentiation of
$\psi_x=U\psi$ and $\phi_x=U\phi$ with respect to $k$ gives
\begin{equation}
 \begin{aligned}
 \partial_x W(\psi,\phi_k)
 &=\ii(\psi_1\phi_2+\psi_2\phi_1),\\
 \partial_x W(\psi_k,\phi)
 &=-\ii(\psi_1\phi_2+\psi_2\phi_1).
 \end{aligned}
 \label{eq:app-norming-wronskians}
\end{equation}
Here subscripts $k$ denote spectral derivatives taken at
fixed $x$ and time, before evaluation at a discrete eigenvalue.
Differentiating $a(k)=W(\psi,\phi)$ also gives
\begin{equation*}
 a'(k)=W(\psi_k,\phi)+W(\psi,\phi_k).
\end{equation*}

At a simple zero $k_\nu\in\C_+$ of $a(k)$,
$\psi(x,k_\nu)=b_\nu\phi(x,k_\nu)$.
The decaying Jost boundary conditions imply
$W(\psi,\phi_k)\to0$ as $x\to+\infty$ and
$W(\psi_k,\phi)\to0$ as $x\to-\infty$.
Integrating Eq.~\eqref{eq:app-norming-wronskians}
with these endpoint conditions yields
\begin{equation}
 \begin{aligned}
 W(\psi,\phi_k)(x,k_\nu)
 &=-2\ii b_\nu\int_x^\infty
       \phi_1(s,k_\nu)\phi_2(s,k_\nu)\,\dd s,\\
 W(\psi_k,\phi)(x,k_\nu)
 &=-2\ii b_\nu\int_{-\infty}^x
       \phi_1(s,k_\nu)\phi_2(s,k_\nu)\,\dd s.
 \end{aligned}
 \label{eq:app-norming-halfline}
\end{equation}

Adding the two relations gives
\begin{equation}
 a'(k_\nu)=-2\ii b_\nu
 \int_{-\infty}^\infty
 \phi_1(x,k_\nu)\phi_2(x,k_\nu)\,\dd x.
 \label{eq:app-norming-integral}
\end{equation}
Using the definition of $C_\nu$ in Eq.~\eqref{eq:norming},
we obtain
\begin{equation}
 2C_\nu\int_{-\infty}^\infty
 \phi_1(x,k_\nu)\phi_2(x,k_\nu)\,\dd x=1.
 \label{eq:app-bilinear-normalization}
\end{equation}

The integral is bilinear, with no complex conjugation,
and is not a positive-definite Hilbert-space norm.
Equation~\eqref{eq:app-bilinear-normalization} can be used
as a consistency check of the classical norming coefficients
computed from matched Jost/Wronskian data.

\section{Binary decomposition of NLS and mKdV temporal phase gates}
\label{app:temporal-phase-synthesis}

The unitary update~\eqref{eq:phase-circuit} applies
$P[-2\Omega(k_l)t]$ to the target qubit, with
$P(\zeta)=\operatorname{diag}(1,\e^{\ii\zeta})$.
Using the spectral grid~\eqref{eq:spectral-grid}, set
\begin{equation}
 k_l=k_{\min}+D_l,\qquad
 D_l=\sum_{s=0}^{m-1}d_s l_s,\qquad
 d_s=2^s\Delta k,\quad l_s\in\{0,1\}.
 \label{eq:appendix-phase-grid}
\end{equation}
Since $l_s^n=l_s$ for positive integers $n$, these phases
have multilinear bit expansions. We denote a target phase
gate controlled on bits $s_1,\ldots,s_j$ by
$\Lambda_{s_1\cdots s_j}[P(\zeta)]$.

\paragraph{Quadratic phase for focusing NLS.}
With $\Omega_{\mathrm{NLS}}(k)=2k^2$, the target phase is
$\theta_l(t)=-4tk_l^2$. Using
\begin{equation*}
 D_l^2=\sum_s d_s^2l_s
       +2\sum_{s<r}d_sd_r l_sl_r,
\end{equation*}
we obtain
\begin{equation}
 \begin{aligned}
 \theta_l={}&\theta_{\mathrm{off}}
    +\sum_s\theta_s l_s
    +\sum_{s<r}\theta_{sr}l_sl_r,\\
 \theta_{\mathrm{off}}={}&-4tk_{\min}^2,~~
 \theta_s={}-4t(2k_{\min}d_s+d_s^2),~~
 \theta_{sr}={}-8td_sd_r.
 \end{aligned}
 \label{eq:nls-phase-coefficients}
\end{equation}

Therefore
\begin{equation}
 U_{\mathrm{evo}}^{\mathrm{NLS}}(t)
 ={}\bigl(I_A\otimes P(\theta_{\mathrm{off}})\bigr)
     \prod_s\Lambda_s[P(\theta_s)]
 \times\prod_{s<r}\Lambda_{sr}[P(\theta_{sr})].
 \label{eq:appendix-nls-gate-product}
\end{equation}
This requires at most $1+m+\binom m2=O(m^2)$
high-level phase gates.

\paragraph{Cubic phase for real mKdV.}
With $\Omega_{\mathrm{mKdV}}(k)=-4k^3$, the target phase
is $\vartheta_l(t)=8tk_l^3$. Besides the expression for
$D_l^2$, we use
\begin{equation*}
 D_l^3={}\sum_s d_s^3l_s
+3\sum_{s<r}d_sd_r(d_s+d_r)l_sl_r+6\sum_{s<r<u}d_sd_rd_u l_sl_rl_u.
\end{equation*}
Expanding $(k_{\min}+D_l)^3$ gives
\begin{equation}
 \begin{aligned}
 \vartheta_l={}&\vartheta_{\mathrm{off}}
  +\sum_s\vartheta_s l_s
  +\sum_{s<r}\vartheta_{sr}l_sl_r
  +\sum_{s<r<u}\vartheta_{sru}l_sl_rl_u,\\
 \vartheta_{\mathrm{off}}={}&8tk_{\min}^3,~~
 \vartheta_s={}8t(3k_{\min}^2d_s
             +3k_{\min}d_s^2+d_s^3),\\
 \vartheta_{sr}={}&8t[6k_{\min}d_sd_r
                 +3d_sd_r(d_s+d_r)],~~
 \vartheta_{sru}={}48td_sd_rd_u.
 \end{aligned}
 \label{eq:mkdv-phase-coefficients}
\end{equation}
Hence the corresponding operator factorization is
\begin{equation}
 \begin{aligned}
 U_{\mathrm{evo}}^{\mathrm{mKdV}}(t)
 ={}&\bigl(I_A\otimes P(\vartheta_{\mathrm{off}})\bigr)
     \prod_s\Lambda_s[P(\vartheta_s)]\\
 &\times\prod_{s<r}\Lambda_{sr}[P(\vartheta_{sr})]
     \prod_{s<r<u}\Lambda_{sru}[P(\vartheta_{sru})].
 \end{aligned}
 \label{eq:appendix-mkdv-gate-product}
\end{equation}
This requires at most
$1+m+\binom m2+\binom m3=O(m^3)$ high-level phase gates.

For $m=3$ (Fig.~\ref{fig:temporal-evolution-circuit}),
$(d_0,d_1,d_2)=(\Delta k,2\Delta k,4\Delta k)$.
NLS requires seven gates: one unconditional, three singly
controlled, and three doubly controlled. Real mKdV adds
$\Lambda_{012}[P(\vartheta_{012})]$ with
$\vartheta_{012}=48td_0d_1d_2$, giving eight gates.
All these diagonal gates commute and implement the
required spectral phases exactly at the logical level;
native-gate decomposition and angle synthesis are excluded.


\section{Numerical settings and resource records}
\label{app:resources}

This appendix summarizes the numerical settings for the benchmarks
in Sec.~\ref{sec:benchmark-setup} and records the circuit resources
of the four reflectionless cases.
The construction and statevector-simulation timings reported below
do not represent quantum-hardware execution costs or establish a
quantum speedup.
The public repository provides the quadrature construction and software requirements. Its README lists the saved inputs and output grids required to replay the reported benchmarks.

\subsection{Numerical settings and reference solutions}
\label{app:numerical-settings}

\noindent\textbf{Reflectionless benchmarks.}
In the order of Table~\ref{tab:soliton-benchmarks}, the
direct-scattering intervals are $[-L,L]$ with $L=12,14,12,16$.
Unless varied in the convergence study, direct scattering uses
$N_s=1024$ spatial slices and $N_k=128$ real spectral samples
on $[-8,8)$.
The output positions and final times are specified in
Table~\ref{tab:soliton-benchmarks}.
Fields are saved at intervals $\Delta t_{\mathrm{out}}=0.1$,
including both $0$ and $T$, giving
$N_{\mathrm{out}}=13,25,13,37$.

The GLM integrals are truncated to $[0,12]$ and evaluated using
$n_{\mathrm G}=33$ Gauss--Legendre quadrature nodes.
Here $n_{\mathrm G}$ counts quadrature nodes, while $n$ in
Sec.~\ref{sec:glm} counts all nodes included in the linear system.
At each $(x_j,t)$, let $A_{d,j}(t)$ denote the local GLM matrix
formed using only the computed discrete scattering data
$\{\widehat k_\nu,\widehat C_\nu(t)\}_{\nu=1}^{N_b}$,
in the coordinates used for preconditioning.
For all four reflectionless benchmarks, we apply
$P_j(t)=A_{d,j}(t)^{-1}$ as a left preconditioner to both
the local matrix and the right-hand side.
The QSVT polynomial degree is $d=33$.
The quadrature node count and polynomial degree are independent
parameters.
The inverse circuits use nine qubits, with the matrix padded
to dimension $128$.

\medskip\noindent\textbf{Nonzero-reflection benchmarks.}
For the real-mKdV cases with $A=0.25,1.2,1.75$, the real spectral
interval is $[-8,8)$.
Pure radiation uses the scattering window $[-18,18]$ and
$N_s=N_k=2048$.
Both mixed cases use $[-24,24]$, $N_s=8192$, and $N_k=16384$.
All three use the GLM integration interval $[0,256]$, with
composite Gauss--Legendre quadrature on $16$ subintervals and
$15$ nodes per subinterval, giving $n_{\mathrm G}=240$.
The QSVT degrees are $d=49,57,101$ in increasing amplitude order,
and the inverse circuits use ten qubits.

For the two mixed real-mKdV cases, each discrete pole contributes
one scaled auxiliary variable, as defined in \texttt{make\_system}
in \texttt{experiments/radiation.py}.
The same LU factors of the
pole Schur complement $K_j$ apply $P_j=A_{d,j}^{-1}$ to the matrix
and right-hand side. The diagonal matrix $E_j$ has unit entries on
the collocation variables and entries $\sqrt{|(K_j)_{\nu\nu}|}$ on
the pole variables. With $S_j=E_j^{-1}$, the solver inputs and
recovery map are
\[
 M_j=E_jP_j\mathsf A_jE_j^{-1},\qquad
 g_j=E_jP_j\mathsf h_j,\qquad \xi_j=E_j^{-1}y_j .
\]
Pure radiation uses $P_j=E_j=I$. In all three cases,
$q(x_j,t)=2\operatorname{Im}c_{j,0}$, where $c_{j,0}$ is the
recovered collocation value at $u=0$.

For each new phase fit, let $s_-$ and $s_+$ bound the singular
values of the matrices sharing the fit, including identity padding.
We set
\[
 \alpha=s_+/0.70,\quad \delta=0.995s_-/\alpha,\quad
 x_{\max}=1.005s_+/\alpha,\quad \eta=0.45\delta ,
\]
with $\delta>0.02$ and $x_{\max}<1$. The code parameter
\texttt{gamma} denotes $\eta$. For the three nonzero-reflection
cases, an original-system relative residual above $10^{-4}$
triggers one QSVT correction with right-hand side
$g_j-M_j\widehat y_j$. The run fails if any final original-system
residual exceeds $10^{-4}$. Reflectionless runs use the tolerance
in the archived configuration. The replay routines assume $g_j\ne0$
when normalizing the circuit input.

\medskip\noindent\textbf{Independent PDE reference.}
The three nonzero-reflection cases use Fourier pseudospectral
spatial discretization and ETDRK4 time integration on the periodic
domain $[-L_{\mathrm{PDE}},L_{\mathrm{PDE}})$, with
$L_{\mathrm{PDE}}=1536$ and $N_{\mathrm{PDE}}=49\,152$ grid points.
The spatial and temporal steps are
\[
 \Delta x_{\mathrm{PDE}}
 =\frac{2L_{\mathrm{PDE}}}{N_{\mathrm{PDE}}}=0.0625,
 \qquad
 \Delta t_{\mathrm{PDE}}=1.25\times10^{-4}.
\]
The comparison intervals and times are given in
Sec.~\ref{sec:benchmark-setup}.


\subsection{Circuit resources and simulation timings}
\label{app:circuit-resources}

\noindent\textbf{Direct scattering.}
Table~\ref{tab:direct-scattering-resources} records circuit
construction and statevector evaluation times for the two
spatial splittings at the same resolution.
The corresponding accuracy comparison is presented in
Sec.~\ref{sec:reflectionless-reconstruction}.

\begin{table}[!htbp]
\centering\small
\caption{Per-circuit construction and statevector simulation
times for Lie--Trotter and midpoint Strang direct scattering
in four reflectionless benchmarks at $N_s=1024$ and $N_k=128$.
Each circuit uses eight logical qubits.}
\label{tab:direct-scattering-resources}
\setlength{\tabcolsep}{6pt}
\begin{tabular}{@{}lrrrr@{}}
\toprule
 & \multicolumn{2}{c}{Lie--Trotter}
 & \multicolumn{2}{c}{Strang}\\
\cmidrule(lr){2-3}\cmidrule(l){4-5}
Case & Build (s) & Statevector (s)
     & Build (s) & Statevector (s)\\
\midrule
NLS single
 & 0.038 & 0.371 & 0.045 & 0.401\\
NLS double
 & 0.039 & 0.380 & 0.046 & 0.424\\
Real mKdV single
 & 0.037 & 0.366 & 0.047 & 0.430\\
Real mKdV double
 & 0.039 & 0.362 & 0.046 & 0.430\\
\bottomrule
\end{tabular}
\end{table}

\medskip\noindent\textbf{Inverse reconstruction.}
Table~\ref{tab:inverse-reconstruction-resources} records the
inverse-stage operation counts and timings for the four
reflectionless cases.
When counting operations, we count one
local inverse-circuit evaluation per saved output point:
\[
 N_{\mathrm{call}}=N_xN_{\mathrm{out}},
 \qquad
 N_W=dN_{\mathrm{call}},
 \qquad d=33.
\]
Here $N_W$ counts calls to the dense signal operation, which
has not been decomposed into native gates.
The counts cover all saved output times, rather than only
the initial and final snapshots in
Table~\ref{tab:initial-final-errors}.


\begin{table}[!htbp]
\centering\small
\caption{Recorded inverse-reconstruction resources for the four
reflectionless benchmarks.
All times are in seconds.
Each local circuit has high-level depth $67$, counting one
dense signal operation as one gate.
The discretization and circuit sizes are specified in
Appendix~\ref{app:numerical-settings}.}
\label{tab:inverse-reconstruction-resources}
\setlength{\tabcolsep}{5pt}
\begin{tabular}{@{}lrrrrrr@{}}
\toprule
Case & $N_{\mathrm{call}}$ & $N_W$
 & $t_{\mathrm{GLM}}$ & $t_{\mathrm{build}}$
 & $t_{\mathrm{SV}}$ & $t_{\mathrm{prec}}$\\
\midrule
NLS single
 & 1573 & 51909
 & 8.751 & 309.395 & 270.166 & 0.413\\
NLS double
 & 3025 & 99825
 & 16.822 & 595.596 & 515.460 & 0.784\\
Real mKdV single
 & 1573 & 51909
 & 8.664 & 301.302 & 264.822 & 0.413\\
Real mKdV double
 & 4477 & 147741
 & 25.464 & 876.906 & 769.414 & 1.223\\
\bottomrule
\end{tabular}
\end{table}

The four timing columns correspond to GLM assembly, circuit
construction, statevector evaluation, and classical
preconditioning.
The historical runs recorded a shared phase-preprocessing time of $1356.311$ s, counted once across the four reflectionless cases. The cached phase sequences specify the QSVT inverse polynomial.
Stage totals include resumed runs with different parallel
settings and are not a controlled wall-clock benchmark.
These tables contain no timing records for the three
nonzero-reflection cases.

\section*{CRediT authorship contribution statement}

\noindent
\textbf{Hongjuan Tian:} Writing -- original draft, Methodology, Formal analysis, Software, Writing -- review \& editing.
\textbf{Jiaxi Peng:} Writing -- review \& editing, Software.
\textbf{Hu Jin:} Writing -- review \& editing, Supervision, Project administration.

\section*{Declaration of competing interest}

The authors declare that they have no known competing financial interests or personal relationships that could have appeared to influence the work reported in this paper.

\section*{Acknowledgements}
The authors are very grateful for Prof. Dajun Zhang’s guidance for IST. This work was supported by the Henan Province “Double First-Class” University High-Level Innovative Talent Overseas Training Program. The support from the Henan Provincial Department of Education and Henan Normal University is gratefully acknowledged.

\section*{Data availability}

The code used for the simulations and error evaluation in this study
is publicly available on GitHub at
\url{https://github.com/TIAN2026-hanyang/HQ-IST-AKNS-USP}.

\section*{Declaration of generative AI and AI-assisted technologies
in the manuscript preparation process}

The authors used ChatGPT and Codex (OpenAI) to assist with language editing,  checks of mathematical derivations,
and development and review of computational code. The authors
reviewed and revised the assisted content and assume full
responsibility for the scientific accuracy, originality and
integrity of the article.

\end{document}